\documentclass[a4paper,11pt]{article}
\pdfoutput=1 
\usepackage{jheppub} 
\usepackage[T1]{fontenc} 
\usepackage{mathtools}

\usepackage{enumitem}
\usepackage{aas_macros}
\usepackage{amsmath,amssymb}
\usepackage{multirow}
\usepackage{cleveref}
\usepackage{siunitx}
\usepackage{enumerate}
\usepackage[dvipsnames]{xcolor}
\usepackage{float}
\usepackage{afterpage}
\usepackage{amsthm}
\usepackage{psfrag}
\usepackage{color}
\usepackage{graphicx}
\usepackage{upgreek}
\usepackage{subcaption}
\usepackage{hyperref}
\usepackage{booktabs}

\usepackage{microtype}
\title{Post-inflationary enhancement of vector dark matter production}

\author[a]{Gustavo Henrique dos Santos,} 
\author[a]{Chee Sheng Fong,}
\author[b,c]{and Moinul Hossain Rahat}
\affiliation[a]{Centro de Ciências Naturais e Humanas,
Universidade Federal do ABC, 09.210-170, Santo André, SP, Brazil}
\affiliation[b]{
Instituto de F\'isica Corpuscular, Universidad de Valencia and CSIC, Edificio Institutos Investigaci\'on, C/Catedr\'atico
Jos\'e Beltr\'an 2, 46980 Paterna, Spain}
\affiliation[c]{FirstPrinciples, 100 University Ave, 5th Floor, Toronto, ON M5J 1V6, Canada}
\emailAdd{gustavo.h@ufabc.edu.br}
\emailAdd{sheng.fong@ufabc.edu.br}
\emailAdd{rahat.moin90@gmail.com}

 \abstract{In single field inflation, a pseudoscalar inflaton field can couple to a new vector gauge boson through the Chern--Simons coupling. This can lead to tachyonic production of one of the transverse modes of the vector field during inflation, and assuming that it is stable or long-lived enough, can make up the entirety of dark matter. 
We revisit the previous work by considering $\alpha$-attractor inflationary potentials and show that the production of the vector field is sensitive to the evolution of Hubble scale as well as the evolution of the inflaton field velocity. We further show that the production continues after inflation, in particular, both transverse modes can experience tachyonic production during the oscillatory periods of the inflaton field after inflation. 
Considering the parameter space which reproduces the Cosmic Microwave Background observables and where backreaction of vector production on inflationary dynamics is negligible, we show that viable dark matter mass can range from 0.1 eV to 0.1 GeV for inflationary Hubble scale of $10^{10}$ GeV to $10^{13}$ GeV.
}

\begin{document}
\maketitle
\flushbottom

\section{Introduction}

Besides a tantalizing hint of an event in the direct-detection LUX-ZEPLIN experiment~\cite{LZ:2026axp}, all evidence of dark matter comes from its gravitational effects. This leaves open how dark matter was produced, including the possibility that its abundance was generated through couplings to fields beyond the Standard Model, such as the inflaton.
In this work, we revisit the scenario of refs.~\cite{Bastero-Gil:2018uel,Bastero-Gil:2021wsf,Jenks:2026ztv}, in which dark matter is a new $U(1)$ vector gauge boson $A$ that couples to a pseudoscalar inflaton $\phi$ through the Chern--Simons coupling $\phi F \tilde F$, where $F$ ($\tilde F$) is the (dual) field strength of $A$ and Lorentz indices are suppressed. Through this coupling, the equations of motion for the transverse modes of $A$ depend on the inflaton velocity $\dot\phi$, leading to efficient tachyonic production in which the mode amplitudes grow exponentially~\cite{Turner:1987bw,Garretson:1992vt,Anber:2006xt}. 
Interestingly, massive vector dark matter produced around the inflationary era has suppressed isocurvature perturbations on cosmological scales, because its power spectrum peaks at much smaller scales, and hence is consistent with Cosmic Microwave Background (CMB) observations~\cite{Graham:2015rva}. This small-scale peak arises differently for the two types of polarization: for the transverse modes produced through the Chern--Simons coupling, the spectrum peaks at momenta around the inflationary Hubble scale~\cite{Bastero-Gil:2018uel,Bastero-Gil:2021wsf}, whereas for the longitudinal mode, which requires the mass to be generated before production, the peak arises from redshifting and its location depends on the vector boson mass~\cite{Graham:2015rva}.\footnote{Instead of coupling to the inflaton, ref.~\cite{Zhang:2025pgb} considered the production of an ultralight vector dark matter through the coupling to an ultralight axion with a flattened potential.}

For concreteness, we consider $\alpha$-attractor inflationary potentials~\cite{Ferrara:2013rsa,Kallosh:2013yoa}, which remain consistent with current CMB measurements~\cite{Planck:2018jri,AtacamaCosmologyTelescope:2025blo,AtacamaCosmologyTelescope:2025nti}. As pointed out in ref.~\cite{Bastero-Gil:2021wsf}, the production of $A$ is sensitive to the evolution of the Hubble scale $H$ and of the inflaton velocity. We extend the previous work by following the production \emph{after} inflation ends, as considered in ref.~\cite{Jenks:2026ztv}, now with a \emph{realistic} inflaton potential that reproduces the CMB observables. In particular, while only one transverse mode can become tachyonic during inflation, we show that both transverse modes can undergo tachyonic production after inflation, when the inflaton oscillates around the minimum of its potential and $\dot\phi$ changes sign. For smaller Chern--Simons couplings, parametric resonance also contributes to the production of both modes~\cite{Jenks:2026ztv}. In general, production in this period dominates over production during inflation because the inflaton velocity is larger.\footnote{Gauge field production after inflation was also studied in refs.~\cite{Adshead:2015pva,Adshead:2018doq} in the context of gauge preheating, where the gauge boson is responsible for reheating rather than being the dark matter.}

The article is organized as follows.
In Section~\ref{sec:vector_boson_production}, we review the vector dark matter model, and in Section~\ref{sec:inflation} we summarize single-field inflation and the $\alpha$-attractor inflationary potentials. 
In Section~\ref{sec:numerical}, we describe the numerical procedure used to compute the production of vector dark matter, and we present our main results in Section~\ref{sec:results}. 
In Section~\ref{sec:pheno}, we discuss two potential signatures of the scenario: scalar non-Gaussianity and primordial gravitational waves. Finally, we conclude in Section~\ref{sec:conclusions}.

\section{Vector dark matter coupled to a pseudoscalar field}
\label{sec:vector_boson_production}

At large scale, our universe is well described by the Friedmann–Lemaître–Robertson–Walker metric given by
\begin{align}
	ds^2 \equiv g_{\mu\nu}dx^\mu dx^\nu 
	= dt^2 - a^2(t) dx_i dx^i 
	= a^2(\tau) (d\tau^2 - \delta_{ij} dx^i dx^j),\label{eq:FLRW_metric}
\end{align}
where $t$ and $\tau$ denote the usual physical and conformal time coordinates, respectively, and $a$ is the scale factor which increases with time. This is the metric we will use throughout our work.

Following refs.~\cite{Bastero-Gil:2018uel,Bastero-Gil:2021wsf}, we consider inflaton $\phi$ to be a pseudoscalar which couples to a $U(1)$ vector gauge boson $A_\mu$ through the Chern--Simons coupling $\phi F^{\mu\nu} \tilde{F}_{\mu\nu}$, where $F_{\mu \nu} \equiv \partial_\mu A_\nu - \partial_\nu A_\mu$ is the field strength and $\tilde{F}^{\mu \nu} \equiv \frac{1}{2}\epsilon^{\mu \nu \alpha \beta} F_{\alpha \beta}/\sqrt{-g}$ is its dual with the determinant of metric tensor $g = \det(g_{\mu\nu})$. 
Here $\epsilon^{\mu \nu \alpha \beta}$ is antisymmetric in any two indices and we adopt $\epsilon^{0123} = +1$. 
The relevant action is given by
\begin{align}
	S = \int d^4x \sqrt{-g} \left[ - \frac{1}{2}\partial_\mu \phi \partial^\mu \phi - V(\phi)  
	- \frac{1}{4}F^{\mu\nu}F_{\mu\nu}+\frac{1}{2}m_A^2 A^\mu A_\mu - 
	\frac{1}{4\Lambda}\phi \Tilde{F}^{\mu\nu}F_{\mu\nu} \right], \label{action}
\end{align}
where $V(\phi)$ is the potential of $\phi$, and $\Lambda$ is some new physics scale where the Chern--Simons coupling is generated.
We will remain agnostic about the exact process (Higgs or Stueckelberg) of the mass $m_A$ generation of $A_\mu$.\footnote{Mass generation of vector dark matter through Higgs mechanism and the associated production mechanism were studied in refs.~\cite{Farzan:2012hh,Cline:2024wja,Cline:2026eps}.}
Whether $m_A$ is generated before vector boson production has important consequences. The longitudinal mode can only be produced if $m_A$ is generated before its production~\cite{Graham:2015rva,Ema:2019yrd,Ahmed:2020fhc,Kolb:2020fwh}. On the other hand, the production of transverse modes can proceed due to the Chern--Simons coupling, whether $m_A$ is generated before or after their production~\cite{Bastero-Gil:2018uel,Bastero-Gil:2021wsf}.

Focusing on high inflationary scales $H_I \sim 10^{10} - 10^{13}$ GeV, we will show that the parameter space that $A_\mu$ can make up all the vector dark matter abundance requires $m_A/H_I \ll 1$ which makes the production of the transverse modes of $A_
\mu$ insensitive to $m_A$. In other words, our analysis holds also if $m_A$ is generated after their production.

To understand the gauge field dynamics, we derive the constraint $\partial_\mu (\sqrt{-g}A^\mu) = 0$ from the action in eq.~\eqref{action}, which gets rid of one of the degrees of freedom of the gauge field. The remaining three degrees of freedom can be decomposed in the helicity basis in terms of three polarization vectors $\boldsymbol{\epsilon}_\lambda$,
\begin{align}
	\mathbf{A}(\tau, \mathbf{x}) = \sum_{\lambda = \pm,0} \int \frac{d^3 k}{(2\pi)^3} 
	\left[ \boldsymbol{\epsilon}_\lambda (\mathbf{k}) a_\lambda (\mathbf{k}) A_\lambda (\tau, k) 
	e^{i \mathbf{k}\cdot \mathbf{x}} + \text{h.c.} \right],\label{gaugedecomp}
\end{align}
where the longitudinal and two transverse modes are denoted by $0$ and $\pm$, respectively. Here the creation/annihilation operators satisfy the usual commutation relations
\begin{align}\label{creationannihilation}
	\left[ a_{\lambda}(\mathbf{k}), a^\dagger_{\lambda'}(\mathbf{k'}) \right] = (2\pi)^3 \delta_{\lambda \lambda'} \delta^{(3)} (\mathbf{k} - \mathbf{k'}),
\end{align}
and the polarization vectors obey
\begin{align}
	\mathbf{k}\cdot \boldsymbol{\epsilon_{\pm}}(\mathbf{k}) = 0,\ \mathbf{k} \times \boldsymbol{\epsilon}_\lambda(\mathbf{k}) = - i \lambda k \boldsymbol{\epsilon}_\lambda(\mathbf{k}),\ \boldsymbol{\epsilon_{\pm}}^*(\mathbf{k}) = \boldsymbol{\epsilon_{\pm}}(-\mathbf{k}),\  \boldsymbol{\epsilon}_{\lambda}^*(\mathbf{k}) \cdot \boldsymbol{\epsilon}_{\lambda'}(\mathbf{k}) = \delta_{\lambda \lambda'}. \label{polarization}
\end{align} 

With the metric \eqref{eq:FLRW_metric}, the equations of motion of these modes are~\cite{Bastero-Gil:2018uel,Bastero-Gil:2021wsf}
\begin{eqnarray}
	A_{0}'' + \frac{2k^2}{k^2 + a^2 m_A^2} a H A_0'+ (k^2 + a^2m_A^2)A_0 & = & 0, \label{eq:EOM_A0}\\
	A_{\pm}''+\left(k^{2} + a^{2}m_A^{2} \pm 2aH\xi k\right)A_{\pm} & = & 0 \label{eq:EOM_Apm},
\end{eqnarray}
where $H = (da/d\tau)/a^2$ is the Hubble rate, the prime denotes derivative with respect to conformal time $\tau$ and we have defined
\begin{equation}
	\xi \equiv \frac{\phi_0'}{2aH\Lambda},
	\label{eq:xi_def}
\end{equation}
with $\phi_0(\tau)$ the homogeneous background value of $\phi$.
It is convenient to define $x \equiv k\tau$ such that eqs.~\eqref{eq:EOM_A0} and \eqref{eq:EOM_Apm} become
\begin{eqnarray}
	\frac{d^2 A_{0}}{dx^2} + \frac{2 a_k H }{1 + a_k^2 m_A^2} \frac{dA_0}{dx}+ (1 + a_k^2m_A^2)A_0 & = & 0, \label{eq:EOM_A0_x}\\
	\frac{d^2 A_{\pm}}{dx^2} +\left(1 + a_k^{2}m_A^{2} \pm 2a_k H\xi \right)A_{\pm} & = & 0 \label{eq:EOM_Apm_x},
\end{eqnarray}
where we have defined $a_k \equiv a/k$. 

For the transverse modes, when the coefficient of $A_\pm$ becomes negative, it will lead to exponential production or the so-called tachyonic production.
The tachyonic production condition for $A_\pm$ translates to
\begin{align}
	\frac{H^2}{m_A^2}\left[\mp \xi - \sqrt{\xi^2 - \left(\frac{m_A}{H}\right)^2}\,\right] < a_k H < \frac{H^2}{m_A^2}\left[\mp \xi + \sqrt{\xi^2 - \left(\frac{m_A}{H}\right)^2} \,\right],\label{eq:tachyonic_window}
\end{align}
where the upper (lower) choice of signs is for $\xi$ negative (positive). 
For small $m_A/H \ll 1$, the tachyonic window becomes
\begin{eqnarray}
    1/(2|\xi|) \lesssim a_k H \lesssim 2 |\xi| H^2/m_A^2. \label{eq:tachynoic_window_small_m}
\end{eqnarray}
Notice that only when $|\xi| > m_A/H$ (including the massless case), it is possible to have tachyonic production. 
During inflation, since the sign of $\xi$ or $\phi_0'$ does not change, only one of the transverse modes will experience tachyonic production. After inflation when $\phi$ is oscillating around the minimum, $\xi$ or $\phi_0'$ can take both signs and both transverse modes can experience tachyonic production. 
For small enough $|\xi|$ such that neither mode enters the tachyonic regime, efficient production can still go through parametric resonance where specific momentum modes experience exponential growth as inflaton field velocity crosses zero~\cite{Kofman:1994rk,Kofman:1997yn,Shtanov:1994ce,Boyanovsky:1994me,Jenks:2026ztv}.
While our study will capture both tachyonic resonance and parametric resonance, we focus on the regime with $|\xi| \geq 1$ at the end of inflation where both transverse modes experience significant period of tachyonic resonance.
Furthermore, we focus in the regime $m_A < H$ where the Boltzmann-like suppression is absent.

As for the longitudinal mode described by eq.~\eqref{eq:EOM_A0_x}, it is independent of the Chern--Simons coupling and can only be produced if the vector boson acquires mass before the onset of production, as shown in refs.~\cite{Graham:2015rva,Ema:2019yrd,Ahmed:2020fhc,Kolb:2020fwh}.
Therefore, we will not repeat their calculations in this work but make use of their results to identify the parameter space where longitudinal mode production can be relevant.

In the next section, we will discuss consistent inflationary and post-inflationary scenarios. By considering a specific inflationary potential $V(\phi)$ and imposing consistency with the CMB observables, the evolutions of $\phi'_0(\tau)$, $a(\tau)$ and $H(\tau)$ will be fixed. We will also discuss possible gauge field contributions to inflationary and post-inflationary dynamics.

\section{Consistent inflationary scenarios}\label{sec:inflation}

Let us define the number of $e$-foldings as
\begin{equation}
    N \equiv \ln\frac{a}{a_{\rm CMB}}, \label{eq:e-foldings}
\end{equation}
where $a_{\rm CMB}$ is the scale factor at time when the perturbations imprinted on the CMB were produced during inflation and $a \geq a_{\rm CMB}$.

While the total duration of inflation cannot be directly probed, the scale factor from when the perturbations imprinted on CMB were produced at $a_{\rm CMB}$ until the end of inflation at $a_{\rm end}$, $N_{\rm end} \equiv \ln(a_{\rm end}/a_{\rm CMB})$, is bounded~\cite{Dodelson:2003vq,Liddle:2003as,Wang:2003qr}.
Let us consider the CMB mode $k_{\rm CMB} = a_{\rm CMB} H_{\rm CMB}$ which exited the horizon during inflation and enters the horizon today at $a_0 H_0$ where $H_x$ denotes the corresponding Hubble scale at epoch $x$. We can write
\begin{equation}
	\frac{k_{\rm CMB}}{a_0 H_0} = \frac{a_{\rm CMB} H_{\rm CMB}}{a_0 H_0} 
	= e^{-N_{\rm end}}\frac{H_{\rm CMB}}{H_{\rm end}} \frac{a_{\rm end} H_{\rm end}}{a_{\rm RH} H_{\rm RH}} \frac{a_{\rm RH} H_{\rm RH}}{a_0 H_0},\label{eq:N_relation}
\end{equation} 
where the subscript ``end'' denotes the end of inflation and ``RH'' denotes the point when reheating completed and the Universe became radiation-dominated.

During the reheating period, assuming a constant equation of state $\omega$, we have
\begin{equation}
	H_{\rm end} = H_{\rm RH} \left(\frac{a_{\rm RH}}{a_{\rm end}}\right)^{\frac{3(1+\omega)}{2}}.\label{eq:end_reheating}
\end{equation}
Next, the Hubble rate at the beginning of radiation-dominated era can be written in terms of Hubble rate today as
\begin{equation}
	H_{\rm RH} = H_0 \sqrt{\Omega_{m,0} \left(\frac{a_0}{a_{\rm RH}}\right)^3 + \Omega_{r,0} \left(\frac{a_0}{a_{\rm RH}}\right)^4}, \label{eq:Hend_HRH}
\end{equation}
where $\Omega_{m,0}$ and $\Omega_{r,0}$ are the energy density fraction of matter (baryons plus dark matter) and radiation (photons plus neutrinos), respectively, and we have dropped the subdominant cosmological constant and curvature terms. Denoting $a_{\rm eq}$ as the scale factor during matter-radiation equality, we have $\Omega_{m,0} a_{\rm eq} = \Omega_{r,0} a_0$ and since $a_{\rm RH} \ll a_{\rm eq}$ (the Universe should be radiation dominated before the Big Bang Nucleosynthesis), we arrive at
\begin{equation}
	\frac{a_{\rm RH}}{a_0} \simeq \sqrt{\frac{H_0}{H_{\rm RH}}} \Omega_{r,0}^{1/4}.\label{eq:reheating_today}
\end{equation}
Substituting eqs.~\eqref{eq:end_reheating} and \eqref{eq:reheating_today} in eq.~\eqref{eq:N_relation}, we obtain
\begin{equation}
	\frac{k_{\rm CMB}}{a_0 H_0} = e^{-N_{\rm end}} \Omega_{r,0}^{1/4} \frac{H_{\rm CMB}}{H_{\rm end}} \left(\frac{H_{\rm end}}{H_{\rm RH}}\right)^{\frac{1+3\omega}{3(1+\omega)}}
	\sqrt{\frac{H_{\rm RH}}{H_0}}.
\end{equation}
Using $H_0 = 2.1324\, h \times 10^{-42}\,{\rm GeV} = 3.3356\,h\times 10^{-4} \,{\rm Mpc^{-1}}$  and $\Omega_{r,0} = 9.02 \times 10^{-5}$, we can then solve for $N_{\rm end}$ as follows
\begin{equation}
	N_{\rm end} = 60.8 - \ln \frac{k_{\rm CMB}}{a_0 H_0} + \frac{1}{2}\ln\frac{H_{{\rm RH}}}{10^{13}\,{\rm GeV}}+\frac{1}{2}\ln\frac{0.7}{h}+\frac{1+3\omega}{3\left(1+\omega\right)}\ln\frac{H_{{\rm end}}}{H_{{\rm RH}}}+\ln\frac{H_{{\rm CMB}}}{H_{{\rm end}}}. \label{eq:N_bound}
\end{equation}

To determine the consistency of a given inflationary potential, we will need to determine the potential parameters and initial conditions which are consistent with the CMB observables that we will discuss next. Then, we can solve for $N_{\rm end}$ and from there, we can further derive constraints on the reheating parameters $\omega$ and $H_{\rm RH}$ after inflation.

\subsection{Single-field inflation}

Let us consider a single inflaton field $\phi$ with action
\begin{align}
	S = \int d^4x \sqrt{-g} \left[ - \frac{1}{2}\partial_\mu \phi \partial^\mu \phi - V(\phi)  
	 \right]. \label{eq:action_phi}
\end{align}
Considering the metric \eqref{eq:FLRW_metric} in the action above, we obtain the equation of motion of $\phi$ as follows
\begin{equation}
	\ddot \phi + 3 H \dot \phi - \frac{1}{a^2} \nabla^2 \phi + \frac{dV}{d\phi} = 0
	, \label{eq:EOM_phi}
\end{equation}
where overdot denotes derivative with respective to $t$ and the Hubble rate $H$ is given by the Friedmann equation
\begin{equation}
	3H^2 M_{\rm Pl}^2
	= \frac{1}{2}\dot{\phi}^2 + \frac{1}{2a^2}(\nabla\phi)^2 + V, \label{eq:H_phi}
\end{equation}
with $M_{\rm Pl} = 2.4\times 10^{18}$ GeV the reduced Planck mass.
 
For convenience, we decompose the inflaton field into a homogeneous background and an inhomogeneous perturbation, $\phi(\mathbf{x},\tau) = {\phi}_0 (\tau) + \delta \phi (\mathbf{x}, \tau)$. From eq.~\eqref{eq:EOM_phi}, the dynamics of the background field is described by the equation of motion
\begin{align}
	{\phi}''_0 + 2 H{\phi}'_0+a^2\frac{dV}{d\phi_0} = 0, 
	\label{eq:backr1}
\end{align}
and from eq.~\eqref{eq:H_phi}, we have
\begin{align}
	3a^2 H^2 M_{\rm Pl}^2 = \frac{1}{2}{\phi'_0}^2 + a^2 V .
	\label{eq:backr2}
\end{align}

The power spectrum of scalar curvature perturbation $\zeta = H \delta \phi/\dot{\phi}_0$ due to inflaton fluctuations $\delta \phi$ is given by the standard result
\begin{equation}
	\Delta_{\zeta}^2 
	= \frac{1}{8\pi^2\epsilon} \left.\frac{H^2}{M_{\rm Pl}^2}\right|_{k=aH}, \label{eq:scalar_power_spectrum}
\end{equation}
where 
$\epsilon$ is the first slow-roll parameter defined by 
\begin{equation}
	\epsilon \equiv -\frac{\dot H}{H^2} = \frac{\dot \phi_0^2}{2M_{\rm Pl}^2 H^2} \simeq \epsilon_V,\label{eq:1st_slow_roll}
\end{equation}
where the last approximation refers to slow-roll approximation $\epsilon \ll 1$ which allows us to relate it to the properties of inflationary potential
\begin{equation}
    \epsilon_V \equiv \frac{M_{\rm Pl}^2}{2} \left(\frac{V_{,\phi}}{V}\right)^2,
    \label{eq:ep_V}
\end{equation}
with $V_{,\phi} = dV/d\phi$.

The scale dependence of the power spectrum can be quantified by the scalar spectral index $n_s$ defined by
\begin{equation}
	n_s - 1 \equiv \frac{d\ln \Delta_{\zeta}^2 }{d\ln k}. \label{eq:def_n_s}
\end{equation}
We can further define the second slow-roll parameter
\begin{equation}
	\eta \equiv -\frac{\ddot H}{2H \dot H} = -\frac{\ddot \phi_0}{H\dot \phi_0}  \simeq \eta_V - \epsilon,\label{eq:2nd_slow_roll}
\end{equation}
where we have defined
\begin{equation}
    \eta_V \equiv M_{\rm Pl}^2 \frac{V_{,\phi\phi}}{V},
    \label{eq:eta_V}
\end{equation}
with $V_{,\phi\phi} = d^2V/d\phi^2$.
Under the slow-roll approximation $\epsilon, |\eta| \ll 1$, we have
\begin{equation}
	n_s \simeq 1 - 4\epsilon + 2\eta \simeq 1 - 6 \epsilon_V + 2 \eta_V. 
    \label{eq:n_s_slow_roll}
\end{equation}

Finally, from eq.~\eqref{eq:def_n_s}, we can also write
\begin{equation}
	\Delta_{\zeta}^2 \equiv A_s \left(\frac{k}{k_{\rm CMB}}\right)^{n_s - 1},\label{eq:scalar_PS_2}
\end{equation}
where $A_s$ and $n_s$ are eqs.~\eqref{eq:scalar_power_spectrum} and \eqref{eq:def_n_s} evaluated at the reference scale $k_{\rm CMB}/ a_{\rm CMB} = H_{\rm CMB}$ which exited the horizon during inflation and enter the horizon today as $k_{\rm CMB}/a_0$.
The most recent CMB measurements of ACT~\cite{AtacamaCosmologyTelescope:2025blo} and Planck~\cite{Planck:2018jri} give $n_s$ and the scalar power spectrum amplitude measured at a reference scale $k_{\rm CMB}/a_0 =0.05\,{\rm Mpc}^{-1}$ is~\cite{AtacamaCosmologyTelescope:2025blo}
\begin{equation}
	n_s = 0.9709 \pm 0.0038,\quad A_s = (2.124 \pm 0.028) \times 10^{-9}.
	\label{eq:measurements}
\end{equation}

For the power spectrum of tensor perturbations, we also have the standard expression
\begin{equation}
	\Delta_h^2 = A_t \left(\frac{k}{k_{\rm CMB}}\right)^{n_t},
\end{equation}
where 
\begin{equation}
	A_t = \frac{2}{\pi^2}\left(\frac{H_{\rm CMB}}{M_{\rm Pl}}\right)^2,
	\quad n_t \equiv - 2 \epsilon_{\rm CMB}, \label{eq:At}
\end{equation}
where $\epsilon_{\rm CMB}$ denotes eq.~\eqref{eq:1st_slow_roll} evaluated at the reference scale $k_{\rm CMB}$.
In terms of the tensor-to-scalar ratio, we have
\begin{equation}
	r \equiv \frac{A_t}{A_s} = 16 \epsilon_{\rm CMB}.
\end{equation}
Planck and BICEP/Keck data together give $r_{0.05\,{\rm Mpc}^{-1}} < 0.036$ at 95\% CL~\cite{BICEP:2021xfz} which together with eqs.~\eqref{eq:measurements} and \eqref{eq:At} translate to 
\begin{equation}
	H_{\rm CMB} < 4.662 \times 10^{13}\,{\rm GeV}.\label{eq:Hlim}
\end{equation}
In this work, we will focus on scenarios with $H_{\rm CMB} \leq 10^{13}$ GeV consistent with the constraint mentioned above.

Since only the background dynamics is considered in the remainder of this article, we henceforth drop the subscript 0 on $\phi_0$ and other background quantities, and simply denote $\phi_0 \to \phi$ etc.

\subsection{$\alpha$-attractor inflationary potentials}

In this work, we will consider $\alpha$-attractor inflationary potentials~\cite{Ferrara:2013rsa,Kallosh:2013yoa}. 
The $\alpha$-attractor potentials can be generally gathered into two mathematical functions, named the T and the E models, given by
\begin{align}
    \text{T model}: \qquad V(\phi, \alpha) &= V_0\ {\text{tanh}}^{2n}{\left[\phi/\left(\sqrt{6\alpha}M_{\rm Pl}\right)\right]}, \label{eq:T_model}    \\
    \text{E model}: \qquad V(\phi, \alpha) &= V_0\ \left\{1 - \exp{\left[-\sqrt{2}\phi/\left(\sqrt{3\alpha} M_{\rm Pl}\right)\right]} \right\}^{2n}\,.
    \label{eq:E_model}
\end{align}
We have focused on the T model with $n=1$, although other models produce similar results. Given the potential, we first proceed to find the initial field value $\phi_{\rm CMB}$ and the parameter $\alpha$ that return observables in agreement eqs.~\eqref{eq:measurements}.

For the T model specifically, ref.~\cite{Kallosh:2013yoa} predicts $n_s$ and $r$ as
\begin{align}
r (\alpha, n, N_{\rm end}) & = {12  \alpha\over N_{\rm end}^2+ {N_{\rm end}\over 2n} g(\alpha,n) + {3\over 4}\alpha} \, ,  \label{eq:r_exact} \\
\notag \\
n_s(\alpha, n, N_{\rm end}) & = {1 - {2 \over N_{\rm end}}   - {3 \alpha \over 4 N_{\rm end}^2} +{ 1\over 2nN_{\rm end}}\left(1 - {1\over N_{\rm end}}\right)g(\alpha,n)
\over 1+ {1\over 2nN_{\rm end}} g(\alpha,n) + {3 \alpha\over 4N_{\rm end}^2}} \, , \label{eq:n_s_exact}
\end{align}
where
\begin{equation}
    g(\alpha,n)\equiv \sqrt{3 \alpha (4 n^2 + 3 \alpha)} \ .
\end{equation}
For large $N_{\rm end}$ and small $\alpha$, this class of models predict universal spectral index $n_s$ and tensor-to-scalar ratio $r$ as follows~\cite{Ferrara:2013rsa,Kallosh:2013yoa}
\begin{equation}
	n_s \simeq 1 - \frac{2}{N_{\rm end}},\quad r \simeq \frac{12 \alpha}{N_{\rm end}^2},\label{eq:alpha_attractor_predictions}
\end{equation}
which is the parameter space we are focusing on. To match the observed spectral index in eq.~\eqref{eq:measurements}, the equation above gives $N_{\rm end} \sim 70$ in tension with eq.~\eqref{eq:N_bound}.
In order to increase $N_{\rm end}$ by decreasing $H_{\rm RH}$, one will need kination-like equation of state $\omega > 1/3$ during reheating.\footnote{According to ref.~\cite{Kallosh:2013yoa}, by considering larger $\alpha \sim 10$ and $n=2$, it is possible to obtain $N_{\rm end} \sim 60$ with a larger spectral index. Since our purpose is not to alleviate this tension, we will not pursue this further here.}

\section{Numerical procedure}
\label{sec:numerical}

During inflation, the Hubble scale decrease from $H_{\rm CMB}$ to $H_{\rm end}$ due to the evolution of $\phi$ as well as $\phi'$.
Approximating $H$ as constant during inflation, we have
\begin{equation}
	H \tau = -\frac{1}{a} + \frac{1}{a_i} + H\tau_i.
\end{equation}
Choosing $\tau_i = -1/(a_i H)$, eq.~\eqref{eq:EOM_Apm} can be written as
\begin{align}
	{{A}''_\pm}+ \left(k^2 + \frac{m_A^2}{H^2\tau^2} \pm \frac{2k\xi}{\tau}\right) {{A}_\pm}  &= 0. \label{eq:EOM_Apm2}
\end{align}
Further approximating $\phi'$ as a constant during inflation, the solution to eq.~\eqref{eq:EOM_Apm2} with initial Bunch-Davies vacuum 
\begin{equation}
	A_{\pm}(-k\tau \gg 1) = \frac{1}{\sqrt{2k}} e^{-i k \tau}, \label{eq:vacuum_mode}
\end{equation}  
can be expressed as~\cite{Meerburg:2012id}
\begin{align}
	{A}_\pm (\tau, k ) =  
	\frac{1} {\sqrt{2k}} e^{\mp\pi \xi/2} W_{\pm i\xi, i\mu}(2ik\tau), \label{eq:Whittaker}
\end{align}
where we have introduced another dimensionless parameter $\mu \equiv \sqrt{(m_A/H)^2 - 1/4}$.  By solving directly eq.~\eqref{eq:EOM_Apm_x}, we will show that eq.~\eqref{eq:Whittaker} is in general not a good approximation.

During and \emph{after} inflation, the vector boson can be produced efficiently due to the Chern--Simons coupling~\cite{Adshead:2015pva}. 
From eqs.~\eqref{eq:xi_def} and \eqref{eq:1st_slow_roll}, we can write
\begin{equation}
	\frac{1}{\Lambda} = \frac{\sqrt{2} |\xi|}{\sqrt{\epsilon}M_{\rm Pl}}.
\end{equation}
Ref.~\cite{Adshead:2015pva} shows that for quadratic potential, the energy density that goes into vector field after inflation is less than 0.3 \% of the inflaton energy density if $\Lambda^{-1} < 35 M_{\rm Pl}^{-1}/\sqrt{8\pi}$ which implies
\begin{equation}
	|\xi| < 4.9 \sqrt{\epsilon}.
    \label{eq:xi_limit}
\end{equation}
Let us define the parameter at the end of inflation as
\begin{equation}
    \xi_{\rm end} \equiv |\xi(\epsilon=1)|.
    \label{eq:xi_end}
\end{equation}
Then eq.~\eqref{eq:xi_limit} translates to $\xi_{\rm end} < 4.9$. 
Therefore, we will restrict our study to $\xi_{\rm end} \leq 5$ such that the backreaction of the coupled field to the inflationary dynamics can be neglected.\footnote{In \cite{Baker:2026xsd,Ferreira:2026klg}, it is shown that substantial backreaction from massive gauge fields can be compatible with CMB constraints on the curvature power spectrum.}
We will verify numerically \emph{a posteriori} that this is indeed the case in Section~\ref{subsec:gauge_dyn}.

So our procedure is as follows.
We first choose an appropriate inflaton potential, and compute its evolution independently of the interactions with our dark matter model during and after inflation. 
Once we have obtained the background evolution, we numerically solve~\eqref{eq:EOM_Apm_x} for a range of comoving momenta $k$ in order to obtain a number or energy density spectrum. This spectrum diverges and must be renormalized before integration, giving the total energy or number density at the end of production. 
In particular, the comoving number density will be conserved at the end of production. By redshifting to today, we can determine the parameter space that reproduces 100\% of currently observed dark matter.

\subsection{Inflationary background}

We have chosen the T model of the $\alpha$-attractor family of potentials with $n=1$ due to its simplicity and compatibility with recent observations, as discussed in Section~\ref{sec:inflation}. In order to obtain the initial field value $\phi_{\rm CMB}$ and the parameter $\alpha$ which reproduce the inflationary dynamics whilst obeying observational constraints in eq.~\eqref{eq:measurements}
for a potential of the type $V(\phi, \alpha)$, we first note that, from eq.~\eqref{eq:Hlim}, limiting ourselves to $H \leq 10^{13}$  GeV is sufficient to fix the upper limit on the tensor-to-scalar ratio. The scalar power spectrum $A_s(\phi_{\rm CMB}, \alpha)$ can be obtained using eq.~\eqref{eq:scalar_power_spectrum}. The spectral index can be computed from the potential eqs.~\eqref{eq:n_s_slow_roll}, \eqref{eq:ep_V} and \eqref{eq:eta_V}.

By solving the system composed of eqs.\eqref{eq:scalar_power_spectrum} and \eqref{eq:n_s_slow_roll}, we can obtain the values of $(\phi_{\rm CMB}, \alpha)$ that satisfy the observational constraints given in eq.~\eqref{eq:measurements}. We numerically solve this system using the \texttt{scipy.optimize.root} function with the hybrid method, implemented in \texttt{Python 3.15} from the \texttt{Anaconda} distribution.

Once equipped with the initial field value and $\alpha$ parameter, we evolve the field equation~\eqref{eq:EOM_phi} using \texttt{scipy.integrate.solve\_ivp}, keeping track of $\epsilon_V$ and the number of e-folds. The end of inflation is determined from the condition $\epsilon_V = 1$, and we allow the field to evolve after inflation up to 4 e-folds, i.e., $N_{\rm post} \equiv N - N_{\rm end} = 4$.
As will be shown later, further evolution leads to negligible increase in particle production.

The physical quantities of interest for the T model considered are shown in Table~\ref{tab:observables}. 
Our numerical simulations reproduce the analytical predictions in eqs.~\eqref{eq:r_exact} and \eqref{eq:n_s_exact} to within 0.07\% for $n_s$ and $5.5\%$ for $r$.
In Table~\ref{tab:CMB_end}, we show how $H$, $\phi$ and $\dot\phi$ change from $a_{\rm CMB}$ to $a_{\rm end}$.
The field velocity undergoes a significantly sharper increase towards the end of inflation at lower energy scales, as shown by the ratio $\dot{\phi}_{\rm end}/\dot{\phi}_{\rm CMB}$. Overall, the common assumption that $H$ remains constant during inflation is well justified, particularly for the lower-energy cases.

\begin{figure}[htp]
    \centering
    \includegraphics[width=0.95\linewidth]{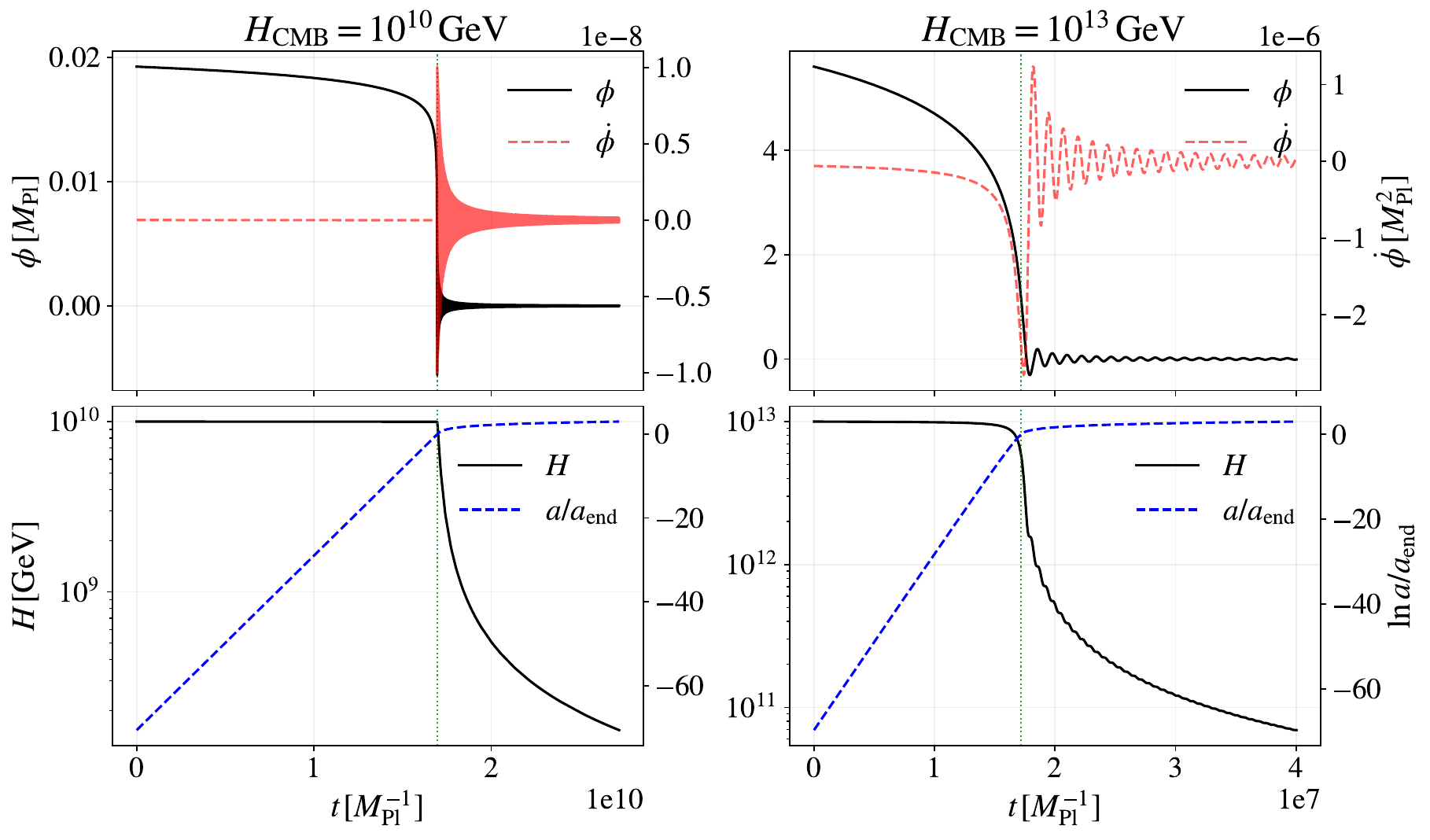}
    \caption{Inflationary and post-inflationary evolution of $\phi$, $\dot \phi$, $H$ and $\ln a/a_{\rm end}$ at $H_{\rm CMB}=10^{10}$ GeV (left) and $10^{13}$ GeV (right).}
    
    \label{fig:post_inflation}
\end{figure}

In fig.~\ref{fig:post_inflation}, we show the evolution of the field value, field velocity, Hubble parameter and scale factor over physical time during the inflationary and post-inflationary periods up to 4 e-folds after the end of inflation. During inflation, the field rolls down slowly while $H$ remains almost constant. The end of inflation is defined as the moment when $\epsilon_V = 1$, at which the field's kinetic energy is comparable to its potential. After that, the field rapidly gains velocity until it reaches the minimum of the potential, and then oscillates around that value. The time scale of the oscillations depends on the energy scale of inflation. For $H_{\rm CMB}=10^{13}$ GeV, few oscillations occur before the 4 e-folds have passed, while for $H_{\rm CMB}=10^{10}$ GeV, thousands of oscillations occur inside the same expansion window.

\begin{table}[]
    \centering
    \small
    \setlength{\tabcolsep}{4pt}
    \begin{tabular}{cccccccc}
        \toprule
        $H_{\rm CMB}$ [GeV] & $\phi_{\rm CMB}$ [$M_{\rm Pl}$] & $\alpha$ & $\dot\phi_{\rm CMB}$ [$M_{\rm Pl}^2$]& $N_{\rm end}$ & $10^{9} A_s$ & $n_s$ & $r$ \\
        \midrule
        $10^{10}$ & 0.019242 & $6.522\times10^{-7}$ & $-6.00\times10^{-14}$ & 70.61 & 2.124 & 0.9709 & $1.656\times10^{-9}$ \\
        $10^{11}$ & 0.146873 & $6.522\times10^{-5}$ & $-6.00\times10^{-12}$ & 70.56 & 2.124 & 0.9709 & $1.656\times10^{-7}$ \\
        $10^{12}$ & 1.013220 & $6.522\times10^{-3}$ & $-6.00\times10^{-10}$ & 70.36 & 2.124 & 0.9709 & $1.656\times10^{-5}$ \\
        $10^{13}$ & 5.608860 & $6.613\times10^{-1}$ & $-6.00\times10^{-8}$ & 69.71 & 2.124 & 0.9708 & $1.656\times10^{-3}$ \\
        \bottomrule
    \end{tabular}

    \caption{Parameter values and predicted observables for the T-model potential. }
    \label{tab:observables}
\end{table}

\begin{table}[]
    \centering
    \begin{tabular}{cccccc}
        \toprule
        $H_{\rm end}/H_{\rm CMB}$ & $\phi_{\rm end}/\phi_{\rm CMB}$ & $\dot\phi_{\rm end}/\dot\phi_{\rm CMB}$ \\
        \midrule
        0.9999 & 0.4090 & 6017 \\
        0.9989 & 0.3808 & 1700 \\
        0.9612 & 0.3275 & 396.7 \\
        0.5760 & 0.2041 & 41.33 \\
        \bottomrule
    \end{tabular}
    \caption{The ratios of final and initial values of the $\phi$ and $\dot\phi$ for $H_{\rm CMB} = \{10^{10},10^{11},10^{12},10^{13}\}$ GeV (top to bottom).}
    \label{tab:CMB_end}
\end{table}

\subsection{Gauge field dynamics}\label{subsec:gauge_dyn}

\begin{figure}[htbp]
    \centering
    \includegraphics[width=0.8\linewidth]{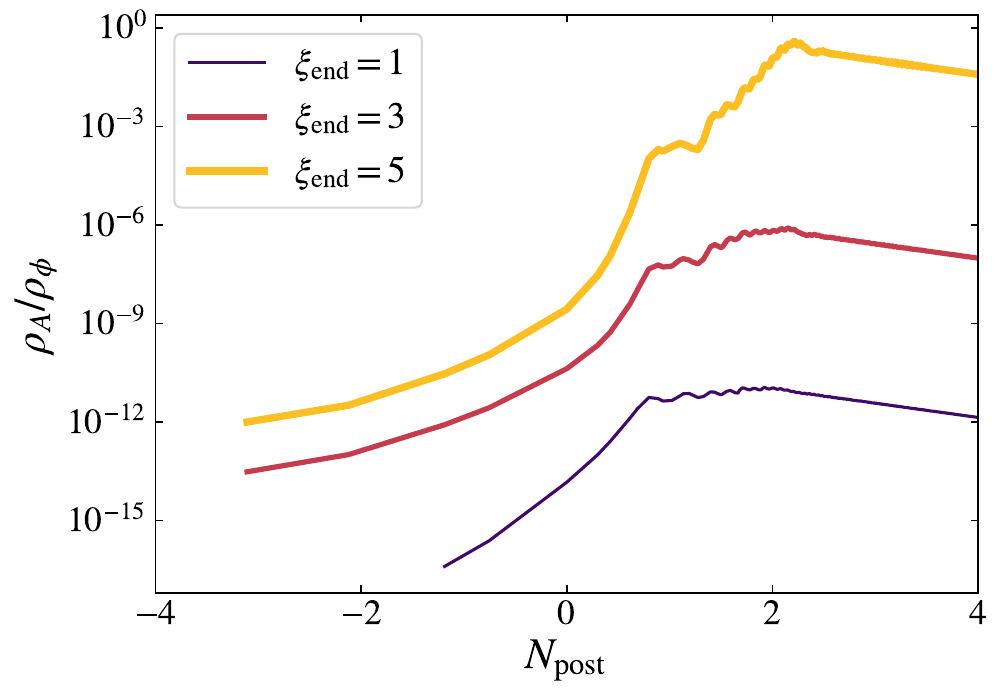}
    \caption{Evolution of the massless vector dark matter to inflaton energy density ratio over time at $H_{\rm CMB} = 10^{13}$ GeV. For sufficiently small $\xi_{\rm end}$, the gauge-field energy density remains subdominant at all times, and backreaction on the inflaton is negligible.
    }
    \label{fig:encomp_evolution}
\end{figure}

Once the background dynamics is specified, we use its values to calculate the dimensionless effective mass parameter 
\begin{equation}
m_{\rm eff}^2 \equiv 1 + a_k^{2}m_A^{2} \pm 2a_k H\xi  \,. \label{eq:meff}
\end{equation}
in eq.~\eqref{eq:EOM_Apm_x}. Solving the equation of motion is non-trivial,  but can be simplified under the assumption that the gauge field does not backreact on the inflaton background dynamics. Given the action of eq.~\eqref{action}, the Klein--Gordon and Friedmann equations for the inflaton are modified from eqs.~\eqref{eq:backr1} and \eqref{eq:backr2} to
\begin{align}
    \phi'' + 2H\phi' + a^2 V_{,\phi}(\phi) &= \frac{a^4}{\Lambda} \left\langle \mathbf{E}\!\cdot\!\mathbf{B} \right\rangle\,, 
    \label{eq:KGbg}\\
    3a^2H^2 M_{\rm Pl}^2 - \frac{1}{2}{\phi'}^2 - a^2 V(\phi) &= \frac{a^2}{2}\left\langle \mathbf{E}^2 + \mathbf{B}^2 + \frac{m_A^2}{a^2}\mathbf{A}^2 \right\rangle\,. 
    \label{eq:friedmann2}
\end{align}
When the energy density stored in the gauge field is small compared to that of the inflaton, the associated field amplitudes are suppressed, and the source term on the right-hand side of eq.~\eqref{eq:KGbg} remains subdominant with respect to $V_{,\phi}$. As a consequence, the inflaton evolution is well approximated by that of the unmodified potential, and backreaction effects can be neglected. Following the discussion from ref.~\cite{Adshead:2015pva} and Section~\ref{sec:vector_boson_production}, we limit ourselves to the parameter range $|\xi_{\rm end}| \leq 5$, for which backreaction effects are expected to be negligible. As shown in fig.~\ref{fig:encomp_evolution}, the gauge-field energy density remains subdominant to the inflaton energy density during and after inflation, ensuring that the inflationary dynamics is not affected.\footnote{With much larger $|\xi_{\rm end}|$, the backreaction starts to affect the inflationary dynamics, e.g., delaying the end of inflation, as explored in ref.~\cite{Figueroa:2024rkr}.}

This way, given any choice of $\xi_{\rm end}$ and $H_{\rm CMB}$, we can numerically evolve eq.~\eqref{eq:EOM_Apm_x} using \texttt{scipy.integrate.solve\_ivp}.  One technical issue arises from the quasi--de Sitter expansion. As inflation proceeds, the scale factor grows exponentially, so that the integrand $dt/a$ is strongly suppressed at late times. As a result, the conformal time
\begin{equation}
    \tau = \int_{a_0}^{a_{\rm end}} \frac{dt}{a}
\end{equation}
rapidly converges and effectively freezes near the end of inflation. In practice, the solver interprets this behavior as a loss of time evolution and fails to advance. This occurs independently of the value chosen for $a_0$.

From eq.~\eqref{eq:tachyonic_window}, we expect the relevant modes to become tachyonic near the end of inflation. It is therefore sufficient to focus the evolution around $a_k \sim 1/H$ and ignore earlier times. In practice, we set $a_{\rm end} = 1$ and start the integration at $a_k > f/H$, where $f$ is a small fraction. This avoids the numerical issues arising from the exponential growth of $a$. When computing a spectrum in the range $\left[k_{\rm min}, k_{\rm max}\right]$, choosing
\begin{equation}
    f = \frac{a_{\rm end} H_{\rm end}}{k_{\rm max}}\,,
\end{equation}
ensures stable and efficient evolution. Alternatively, it is possible to start the evolution at $a_{\rm ini}/a_{\rm end} = 0.01$ or some smaller value.

\subsection{Vector dark matter abundance}

By taking the spatial average, the energy densities for the transverse modes can be written as~\cite{Bastero-Gil:2021wsf}
\begin{eqnarray}
	\rho_{A_\pm} &=&
	\frac{1}{4\pi^2 a^4} \int dk\ k^2 \left[ |{A_\pm}'|^2+(k^2+a^2 m_A^2) |A_\pm|^2 \right].  \label{eq:rhoA_pm}
\end{eqnarray}
Comparing to the definition of energy density $\rho_i$ of species $i$ of mass $m_i$ in terms of its phase space distribution $f_i$
\begin{eqnarray}
	\rho_i \equiv \frac{1}{2\pi^2 a^4}\int dk \,k^2 \sqrt{k^2 + a^2 m_i^2} f_i,\label{eq:en_density}
\end{eqnarray}
we identify the phase space distributions for the transverse modes as
\begin{eqnarray}
	f_{A_\pm} &=& \frac{1}{2\sqrt{k^2 + a^2 m_A^2}}\left[ |{A_\pm}'|^2+(k^2+a^2 m_A^2) |A_\pm|^2 \right].\label{eq:distr_func}
\end{eqnarray}
For instance, using eq.~\eqref{eq:vacuum_mode}, we obtain, for the vacuum
\begin{eqnarray}
	f_{A_\pm}(\tau_0) &=& \frac{k}{4\sqrt{k^2 + a^2 m_A^2}}\left( 1 +\frac{k^2+a^2 m_A^2}{k^2} \right).
\end{eqnarray}
In the massless limit, $f_{A_\pm}(\tau_0) \to 1/2$ as expected.
With $f_i$, the number density of $i$ can be determined as follows 
\begin{eqnarray}
	n_i \equiv \frac{1}{2\pi^2 a^3}\int dk \,k^2 f_i.\label{eq:num_density}
\end{eqnarray}
After production ends, the comoving number density $n_i a^3$ will be constant. 

Let us denote the scale factor at the end of vector boson production as $a_{\rm prod}$ and the corresponding Hubble scale as $H_{\rm prod}$. 
As we will show later, in general, production continues after inflation ends at $a_{\rm end}$, i.e., $a_{\rm prod} > a_{\rm end}$.
Reheating can happen ``instantaneously'' at $a_{\rm RH} = a_{\rm prod}$ ($H_{\rm RH} = H_{\rm prod}$) or later at $a_{\rm RH} > a_{\rm prod}$ ($H_{\rm RH} < H_{\rm prod}$). We will remain agnostic about how the energy density in $\phi$ is transferred to the Standard Model (SM) sector.

In both cases, we can estimate the reheating temperature by setting $3M_{{\rm Pl}}^{2}H_{{\rm RH}}^{2}=\rho_{r}\left(T_{{\rm RH}}\right)$
where $\rho_{r}$ is the radiation energy density, giving
\begin{eqnarray}
	T_{{\rm RH}} & = & \left[\frac{90}{\pi^{2}g_{\star}\left(T_{{\rm RH}}\right)}\right]^{1/4}\sqrt{M_{{\rm Pl}}H_{{\rm RH}}}. 
    \label{eq:TRH}
\end{eqnarray}
After reheating, assuming that the thermal bath is close to equilibrium
with no additional entropy injection, comoving entropy is conserved
$sa^{3}={\rm constant}$ where the entropy density is $s=\frac{2\pi^{2}}{45}g_{\star S}\left(T\right)T^{3}$
with $g_{\star S}\left(T\right)$ the effective relativistic degrees
of freedom for entropy.
We will adopt the SM values, $g_{\star s}(T \gg 100\,{\rm GeV}) = 106.75$ and $g_{\star,s}(T_0) = 3.91$ where $T_0 = 2.73 \,{\rm K} = 2.35\times10^{-4}\,{\rm eV}$ is the photon temperature today.

After production ends, the number density will just be diluted purely due to expansion as $a^{-3}$ giving the number density at $a > a_{\rm prod}$ as $n_i(a) = (a_{\rm prod}/a)^3 n_i(a_{\rm prod})$ where
\begin{eqnarray} \label{eq:aprod_a}
	\frac{a_{{\rm prod}}^{3}}{a^{3}} & = & \frac{a_{{\rm prod}}^{3}}{a_{{\rm RH}}^{3}}\frac{a_{{\rm RH}}^{3}}{a^{3}}
	=\left(\frac{H_{{\rm RH}}}{H_{{\rm prod}}}\right)^{\frac{2}{1+\omega}}\frac{g_{\star S}\left(T\right)T^{3}}{g_{\star S}\left(T_{{\rm RH}}\right)T_{{\rm RH}}^{3}}\equiv D\left(H_{{\rm RH}},H_{{\rm prod}},\omega,T\right),
    \label{eq:dilution}
\end{eqnarray}
where in the second equality, we have used eq.~\eqref{eq:end_reheating} by substituting $a_{\rm end} \to a_{\rm prod}$ for the first factor and comoving entropy conservation for the second factor.
Notice that from $a_{\rm end}$ to $a_{\rm prod}$, the cosmic equation of state is determined by the form of inflationary potential. For T model with $n=1$ of eq.~\eqref{eq:T_model} that we consider in this work, we have a matter-like equation of state.

Denoting $n_A$ as the total number density of both transverse modes, the vector boson contribution to the dark matter abundance today is
\begin{eqnarray}
	\Omega_{A} h^2 & \equiv & \frac{\rho_A(T_0)}{\rho_{c,0}} h^2
    =\frac{m_A n_A(a_{\rm prod}) D\left(H_{{\rm RH}},H_{{\rm prod}},\omega,T_{0}\right)}{8.1\times10^{-47} \,{\rm GeV}^{4}},\label{eq:final_abundance}
\end{eqnarray}
where $\rho_{c,0}\equiv3H_{0}^{2}M_{{\rm Pl}}^{2}$ is the cosmic critical density today and the Hubble rate today $H_0$ is parametrized by dimensionless $h$ as $H_{0}=100h\,{\rm km/s/Mpc}$.
This should be compared to the observed dark matter abundance $\Omega_A^{\rm obs}h^2 = 0.1200 \pm 0.0012$ \cite{Planck:2018vyg}.
In writing the relation above, we have assumed the dark matter today to be nonrelativistic, as it should, by writing $\rho_A(T_0) = m_A n_A(T_0)$. 

For completeness, we will quote the results of ref.~\cite{Ahmed:2020fhc} for longitudinal mode production assuming a constant Hubble scale $H_{\rm CMB} = H_{\rm end}$ during inflation and a constant equation of state during reheating $\omega$ 
\begin{align}
	\Omega_{A_0} h^2&\approx 1.27\!\times\!10^{-22} \!\times\!\begin{dcases}
		\left(\frac{1}{2}+\frac{1+3w}{3(1-w)}  \right) \bigg(\frac{m_A}{H_{\rm end}}\bigg)^{\!\frac{2w}{1+w}}\, H_{\rm RH}^{1/2} \,H_{\rm end}^2 , \qquad& H_{\rm RH}\!\leq\!m_A\!<\!H_{\rm end},\\
		\bigg(\frac{3}{2} + \frac{1+3w}{3(1-w)}\sqrt\frac{m_A}{H_{\rm end}}\bigg)\sqrt{m_A}\,H_{\rm end}^2 \,, \qquad& m_A\!<\!H_{\rm RH}\,.
	\end{dcases}	
	\label{eq:longitudinal_relic}
\end{align}
One should bear in mind that longitudinal mode is only relevant when the vector boson acquires a mass before the onset of production.

Finally, we would like to estimate vector dark matter production from perturbative inflaton decay $\phi \to AA$ during reheating. 
Assuming production starts from $a_{\rm end}$, we have for $a > a_{\rm end}$, the energy density of $A$ produced from perturbative decay during $\phi$ matter domination era is 
\begin{equation}
    \tilde\rho_A(a) = \frac{6}{5} H_{\rm end} M_{Pl}^2 \Gamma_{\phi\to AA} 
    \left(\frac{a_{\rm end}}{a}\right)^4
    \left[\left(\frac{a}{a_{\rm end}}\right)^{5/2}-1\right],
\end{equation}
where the decay width is $\Gamma_{\phi \to AA} = m_\phi^3/(64 \pi \Lambda^3)$ assuming $m_\phi \gg m_A$ where $m_\phi$ is determined from the curvature of the potential when $\phi$ is oscillating around the minimum. Using the $\alpha$-attractor potential in eq.~\eqref{eq:T_model} with $n=1$ and the definition in eq.~\eqref{eq:xi_end}, we have
\begin{equation}
    m_\phi = \frac{H_{\rm CMB}}{\alpha^{1/2} \tanh\left[\frac{\phi_{\rm CMB}}{\sqrt{6\alpha} M_{\rm Pl}}\right]} ,\quad
    \Gamma_{\phi\to AA} = \frac{\xi_{\rm end}^2}{32 \pi M_{\rm Pl}^2} \frac{H_{\rm CMB}^3}{\alpha^{3/2} \tanh^3\left[\frac{\phi_{\rm CMB}}{\sqrt{6\alpha} M_{\rm Pl}}\right]}.
\end{equation}
Conservatively assuming all $A$ to be produced at $a_{\rm prod}$ with momentum $m_\phi/2$, its energy density first dilutes as radiation $\tilde\rho_A \propto a^{-4}$ until when its momentum redshifts to $m_A$, it starts to dilute as matter $\tilde\rho_A \propto a^{-3}$. Under this approximation, its abundance today can be written as 
\begin{equation}
    \tilde\Omega_A h^2 = \frac{\tilde \rho_A(a_{\rm prod})}{8.1 \times 10^{-47} \,{\rm GeV}^4} 
    \left(\frac{2m_A}{m_\phi}\right) \left(\frac{T_0}{T_{\rm prod}}\right)^3 \frac{g_{\star S}(T_0)}{g_{\star S}(T_{\rm prod})},
    \label{eq:Omega_A_perturbative}
\end{equation}
where assuming instantaneous reheating at the end of production, we have
\begin{equation}
    T_{\rm prod} = \left[\frac{90}{\pi^{2}g_{\star}\left(T_{{\rm prod}}\right)}\right]^{1/4}\sqrt{M_{{\rm Pl}}H_{{\rm end}} \left(\frac{a_{\rm end}}{a_{\rm prod}}\right)^{3/2}}. 
\end{equation}
Considering $N_{\rm post} = 4$ or $a_{\rm end}/a_{\rm prod} = e^{-4}$, we have for $H_{\rm CMB} = 10^{13}$ GeV and $\xi_{\rm end} = 1(5)$, the required mass to explain the observed dark matter abundance is $m_A = 0.087 (0.0035)\,{\rm GeV}$ and for $H_{\rm CMB} = 10^{10}$ GeV and $\xi_{\rm end} = 1(5)$, we have $m_A = 0.0036 (0.00015)\,{\rm GeV}$. As we will see in the section section, this contribution remains subdominant compared to the non-perturbative production considered in this work.

\subsection{Spectral renormalization}

After solving the field equation for the transverse modes of vector boson in eq.~\eqref{eq:EOM_Apm_x}, we can determine its value at any instant in time for a range of comoving momenta $k$, producing a number (or energy) density spectrum from eq.~\eqref{eq:num_density} (or~\eqref{eq:en_density}). 

These spectra are UV divergent and therefore require regularization before performing the momentum integration. Following ref.~\cite{Bastero-Gil:2021wsf}, we employ zeroth-order adiabatic regularization, subtracting only the vacuum contribution in the distribution function which is proportional to $k^4$ as follows
\begin{equation}
     \hat f_i \equiv f_i - f_i(\tau_0).
\end{equation}
After the leading order subtraction, one would still expect divergence with softer power in $k$ due to incomplete subtraction.

In order to regularize the numerical spectra, we introduced a UV cutoff, defined differently for the inflationary and post-inflationary cases. For the inflationary case, we used the tachyonic condition in eq.~\eqref{eq:tachyonic_window}
\begin{align}
k_{\rm cut}/(aH)_{\rm end} = |\xi| + \sqrt{\xi^2 - (m_A/H_{\rm CMB})^2},
\end{align}
to establish the maximum comoving momentum that can experience tachyonic instability. 
Unfortunately, this criterion does not work for the post-inflationary production. After determining the maximum $k$ that could possibly experiment tachyonic instability, we observe that, for many cases, this value does not encompass the peak of the spectrum and therefore misses a significant fraction of particle production. In other words, the tachyonic window is not a realistic description of growing modes and a cutoff must be found using different techniques.

In order to account for the full post-inflationary production, we numerically analyzed the renormalized number density spectra and determined the maximum momentum that consistently shows nonzero production across all combinations of $(H, \xi_{\rm end})$, and disregard any higher momenta densities as numerical irregularities.

\section{Results}\label{sec:results}

Near the end of inflation, the background field velocity starts to ramp up and drive further particle production. Production is affected by the scale of inflation, the coupling parameters $\xi_{\rm end}$, inflaton velocity and, as we will show now, the duration of the production period, which can be extended after inflation if we delay reheating. Furthermore, the parameter space that reproduces the currently observed dark matter abundance is also affected by the post-inflationary dynamics as the equation of state of the universe varies in the presence of the inflaton field.

\subsection{Tachyonic window}

\begin{figure}
    \centering
    \includegraphics[width=\linewidth]{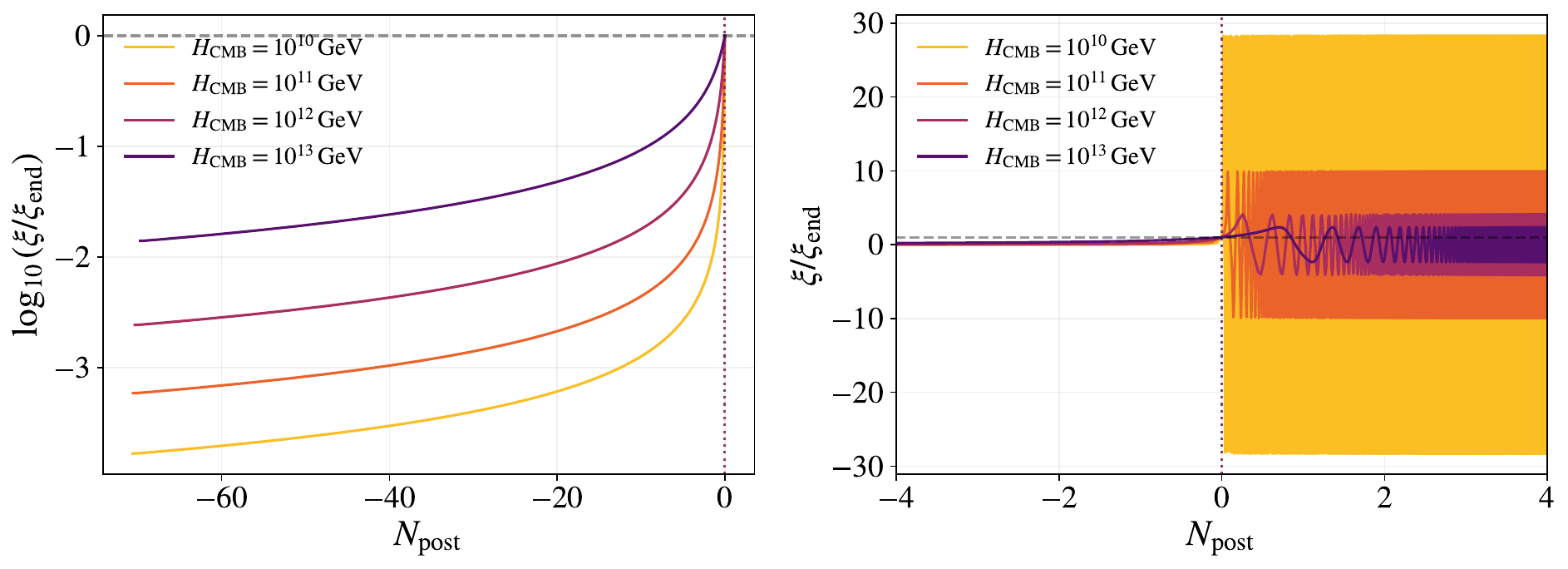}
    \caption{Evolution of $\xi/\xi_{\rm end}$ over time. For the left plot, only the evolution during inflation is considered. We observe that the ratio $\xi_{\rm end}/\xi_{\rm CMB}$ increases by many orders of magnitude for lower-scale inflation due to the behavior of $\dot{\phi}$ discussed in text. For the right plot, we examine post-inflationary behavior. Lower-scale inflation produces higher absolute values of $\xi/\xi_{\rm end}$, which results in more efficient production.}
    \label{fig:xi_evolution}
\end{figure}

From eq.~\eqref{eq:EOM_Apm_x},  the tachyonic instability will occur when
$m_{\rm eff}^2$ defined in eq.~\eqref{eq:meff} is smaller than 0.
This condition depends on the sign of $\xi$, which is dependent on the inflaton velocity. 
As can be seen in fig.~\ref{fig:xi_evolution}, during inflation, $\xi$ maintains the same sign at all times (which is negative for our choice), and therefore only one of the helicities of the vector boson ($A_+$) experiences tachyonic production. After inflation ends, the inflaton field rapidly rolls down towards the minimum of its potential and starts oscillating around it. This causes an alternation in the sign of $\xi$, allowing the $A_-$ mode to become tachyonic too. Therefore, post-inflationary production includes both helicities of the gauge boson.

In fig.~\ref{fig:xi_evolution}, we also notice that the change in $\xi$ is Hubble scale dependent, with lower-scale inflation exhibiting a proportionally larger variation due to how the background field velocity behaves -- the field rolls slower for a longer time to match the observed amplitude of scalar power spectrum, followed by a sharper drop in the field value in order to end the inflation (left plot). This also results in larger oscillation amplitude for smaller $H_{\rm CMB}$ (right plot).

\begin{figure}
    \centering
    \includegraphics[width=0.95\linewidth]{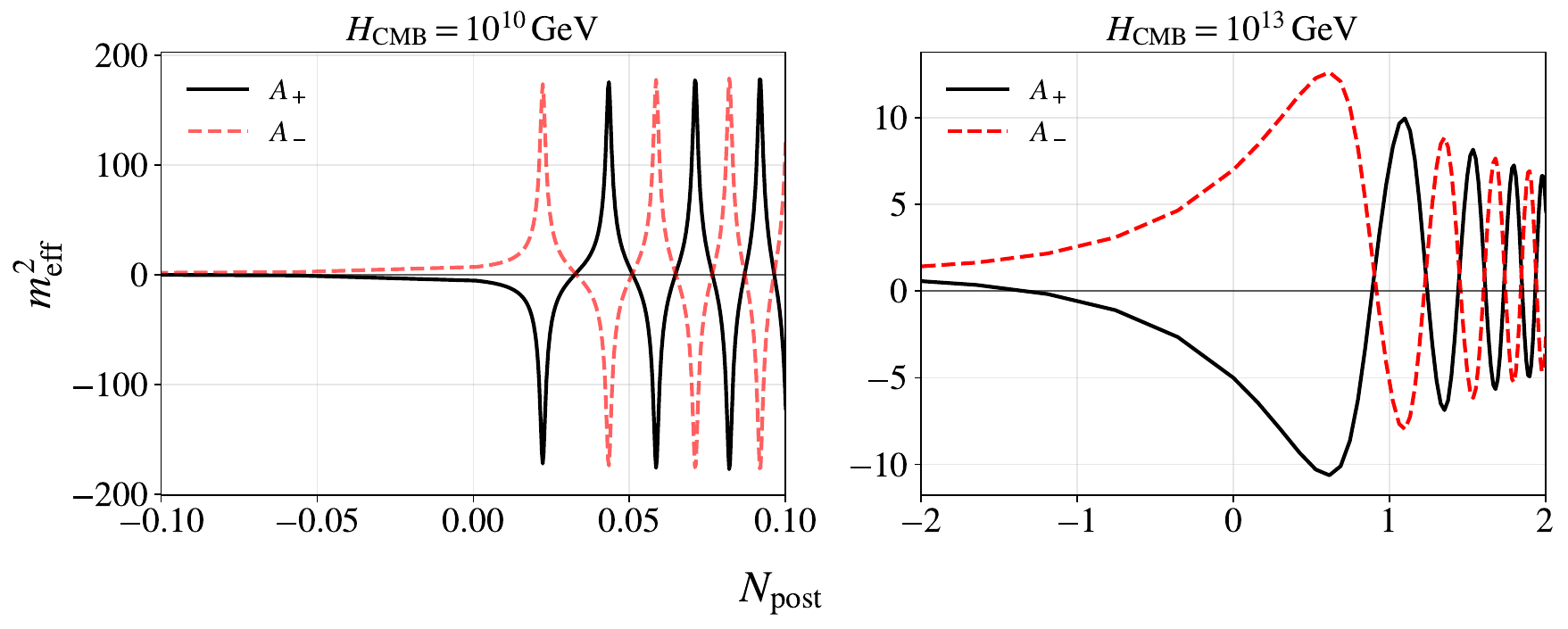}
    \caption{Evolution of the effective mass term for wavenumber $k=a_{\rm end}H_{\rm end}$ with varying $H_{\rm CMB}$, $m_A/H_{\rm end} = 10^{-5}$ and $\xi_{\rm end} = 3$. Tachyonic regime happens at $m_{\rm eff}^2 < 0$, which lasts for more post-inflationary field oscillations at lower scale inflation. The $A_-$ modes only become tachyonic after inflation ends.
    }
    \label{fig:tachyonic_window}
\end{figure}

\begin{figure}
    \centering
    \includegraphics[width=0.95\linewidth]{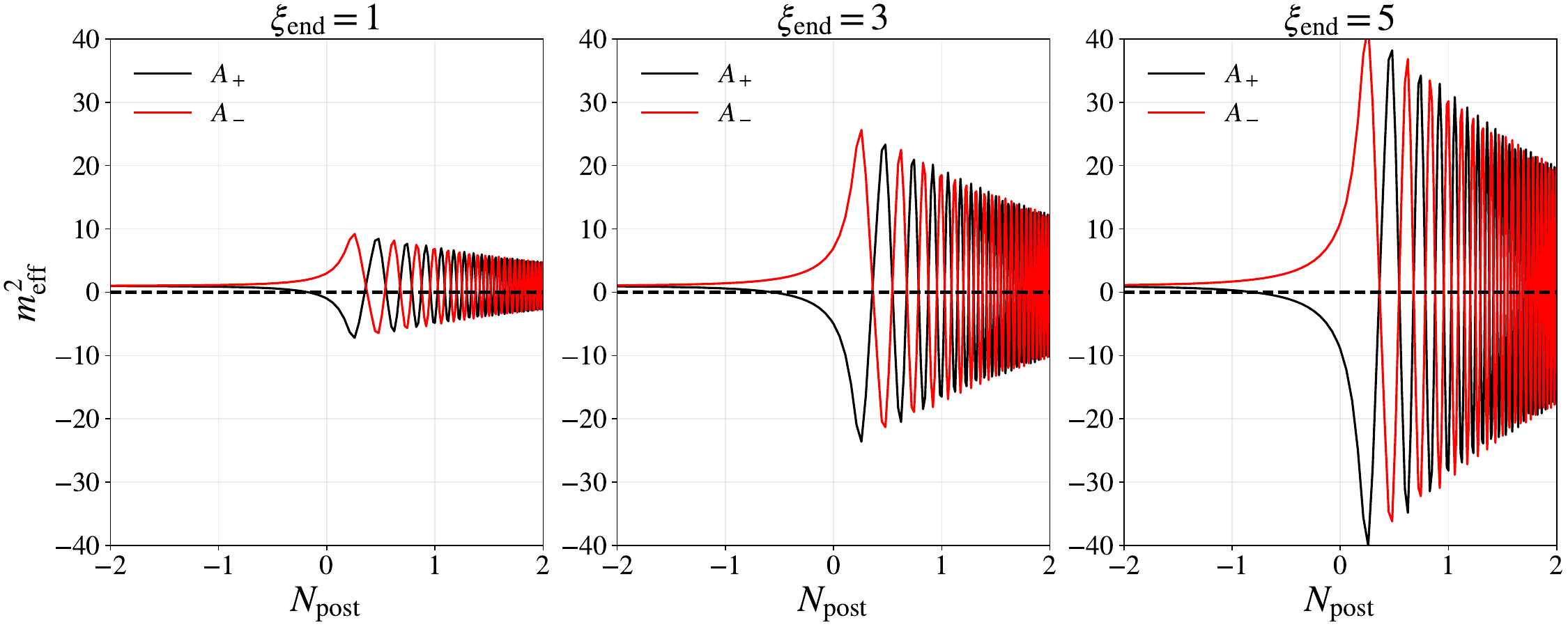}
    \caption{Effect of $\xi_{\rm end}$ on the tachyonic window at $H_{\rm CMB} = 10^{12}$ GeV, $m_A/H_{\rm end} = 10^{-5}$, for $k=(aH)_{\rm end}$. 
    }
    \label{fig:tw_xi}
\end{figure}

To better visualize the effects of the oscillations in particle production, consider the evolution of the effective mass parameter shown in figs.~\ref{fig:tachyonic_window} and~\ref{fig:tw_xi} for $m_A/H_{\rm end} = 10^{-5}$ (for this choice, $m_A$ is practically irrelevant). Particle production is enhanced when $m_{\rm eff}^2 < 0$, which happens alternately for the $A_+$ and $A_-$ modes after inflation.
In fig.~\ref{fig:tachyonic_window}, we see that for lower $H_{\rm CMB}$ (left plot), both helicities are expected to be produced in approximately equal amount while for higher $H_{\rm CMB}$ (right plot), we expect $A_+$ mode to be produced more than $A_-$ since $A_+$ spends relatively more time in the early stage when $|m_{\rm eff}^2|$ is larger.
In fig.~\ref{fig:tw_xi}, we see that $|m_{\rm eff}^2|$ is proportional to $\xi_{\rm end}$ and therefore the efficiency of production increases with $\xi_{\rm end}$.

\subsection{Inflationary and post-inflationary production}

\begin{figure}
    \centering
    \includegraphics[width=0.85\linewidth]{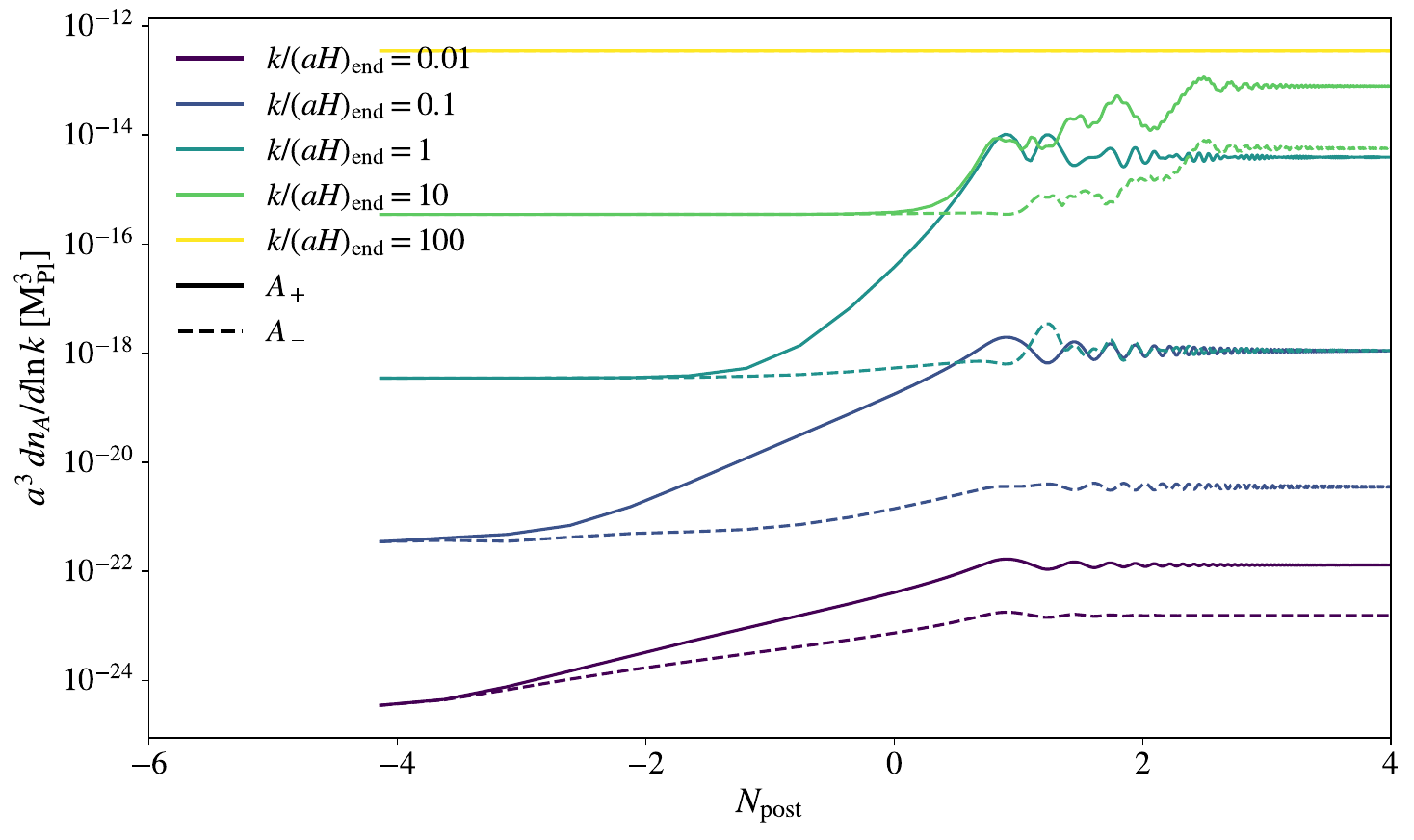}
    \caption{Evolution of the comoving number density of the massless $A_+$ and $A_-$ modes with different momenta, using  $H_{\rm CMB} = 10^{13}$ GeV and $\xi_{\rm end} = 3$.
    }
    \label{fig:number_densities}
\end{figure}

For each different comoving momentum mode, the gauge field will experience different tachyonic windows, but every mode enters and later on leaves this instability period, reaching a peaked amplitude. Fig.~\ref{fig:number_densities} demonstrates the differential comoving number density for a few of these $k$ modes, including both helicities. 
Here we have set $m_A = 0$ since we will see later that for the parameter space where dark vector boson makes up all the dark matter, it is required that $m_A/H_{\rm end} \ll 1$ rendering production insensitive to $m_A$.
The $A_-$ mode can be produced before inflation, although at smaller quantities, since it is not undergoing tachyonic production. Observe how the peak of production happens slightly after inflation ends. 
Notice that the higher momenta are populated later. In principle, even higher momenta modes will be populated by extending post-inflationary evolution due to parametric resonance~\cite{Jenks:2026ztv}. 
By restricting our study to $\xi_{\rm end} \geq 1$, while parametric resonance does play a role, majority of the production comes from tachyonic resonance.

\begin{figure}
    \centering
    \includegraphics[width=0.95\linewidth]{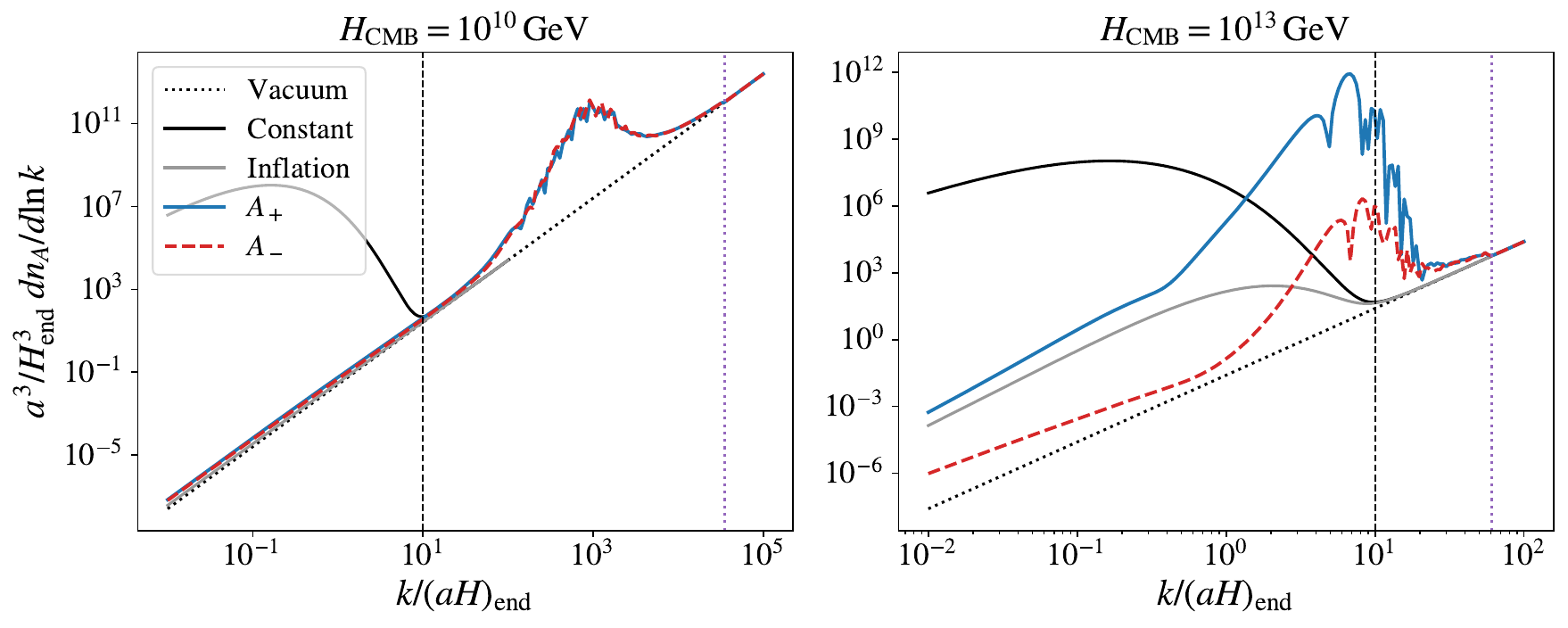}
    \caption{Massless vector dark matter comoving number density normalized at the end of production ($a_{\rm prod}$) for low and high scale inflation, with $\xi_{\rm end} = 5$. The constant label represents the approximation from eq.~\eqref{eq:Whittaker}. The inflation label represents production only during inflation, and the colored labels represent post-inflationary production up to 
    4 e-folds after inflation. The diagonal dotted line represents the vacuum. The vertical lines are the cutoffs taken before spectrum integration after zeroth-order renormalization, with the black line being the maximum tachyonic production taken analytically, and the purple line being the cutoff for 4 e-folds after inflation.
    }
    \label{fig:n_spectra}
\end{figure}

The resulting spectra at different inflationary scales 4 e-folds after inflation is shown in fig.~\ref{fig:n_spectra}. The black solid line represents the analytic approximation of eq.~\eqref{eq:Whittaker} taking $H, \xi$ as constants -- it greatly overestimates the production of lower momentum modes, in comparison with the result from production only during inflation, represented in gray. For higher scale inflation, the $A_+$ (solid blue) mode dominates over the $A_-$ (dashed red), since it has proportionally longer time experimenting tachyonic instability when $|m_{\rm eff}^2|$ is larger. For lower scale, both modes experience roughly equal amounts of production time with similar $|m_{\rm eff}^2|$, and thus the parity asymmetry is washed out by the production mechanism.

An important point to be considered is how the axis scales on these plots can be misleading. Since the $y$-axis is in log scale, the peak of the spectrum actually represents a much more significant fraction of produced particles than it looks like. Overall, in some cases the highest peak of the spectrum concentrates over 95\% of the particles with a very specific momentum that depends on inflation scale. This also allows us to deduce at which instant in time production has peaked, after which any further increase in number density is negligible.

\begin{figure}
    \centering
    \includegraphics[width=\linewidth]{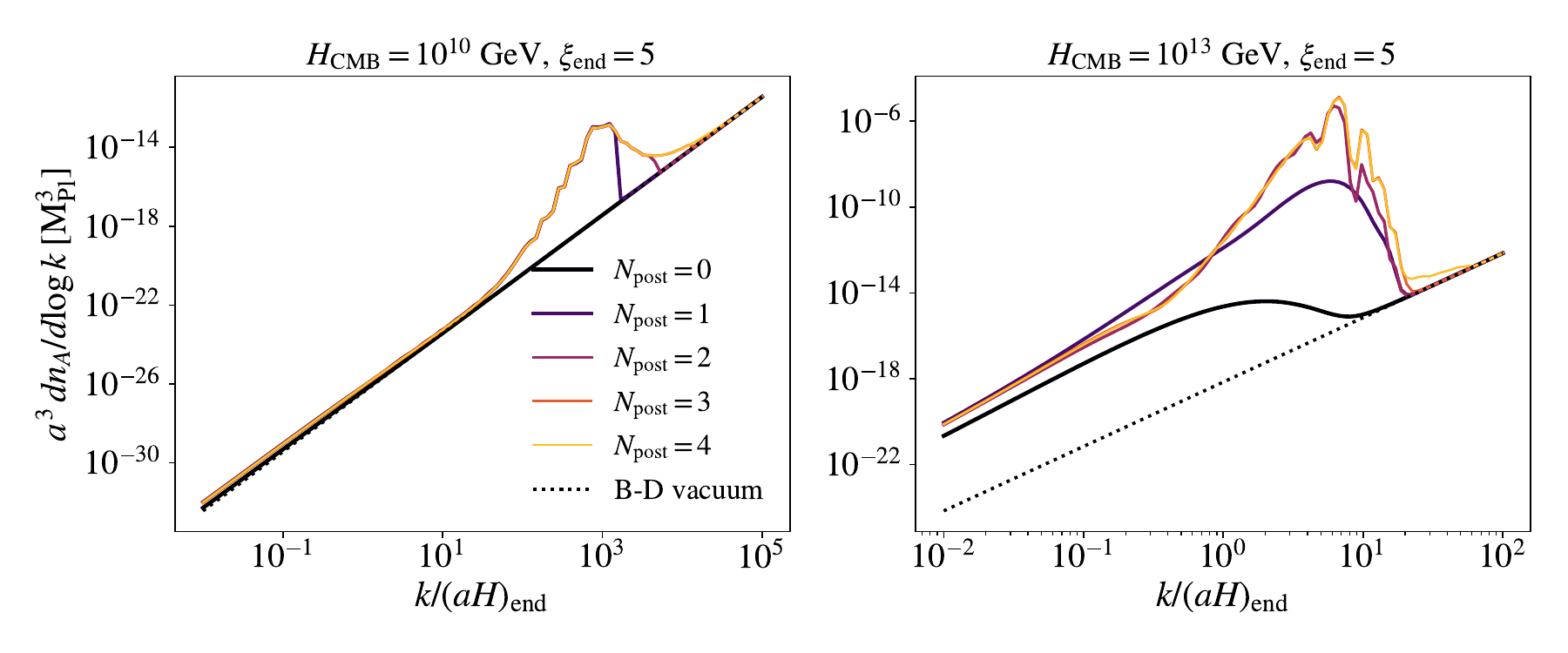}
    \caption{Evolution of the comoving number density spectra of massless vector dark matter with post-inflationary e-folds. Almost all of the produced particles are concentrated near the peak of the spectrum. For lower scale, this peak in production is reached after 1 e-fold, while higher scales require more time for production to peak.
    }
    \label{fig:spectra_per_n}
\end{figure}

The evolution of the spectra (summing both helicities) with $N_{\rm post}$ is shown in fig.~\ref{fig:spectra_per_n}. For low scale inflation, only 1 e-fold after inflation is already sufficient to produce a peaked spectrum, and any further evolution of the fields leads to similar particle densities. When inflation scale is increased, the spectra slowly change their shape and increase their amplitude, which is peaked after 3 e-folds for $H_{\rm CMB} = 10^{13}$ GeV. Between 3 and 4 e-folds, the spectrum gains a UV tail, which is mainly due to parametric resonance, contributing in a proportionally small amount.

\begin{figure}
    \centering
    \includegraphics[width=0.8\linewidth]{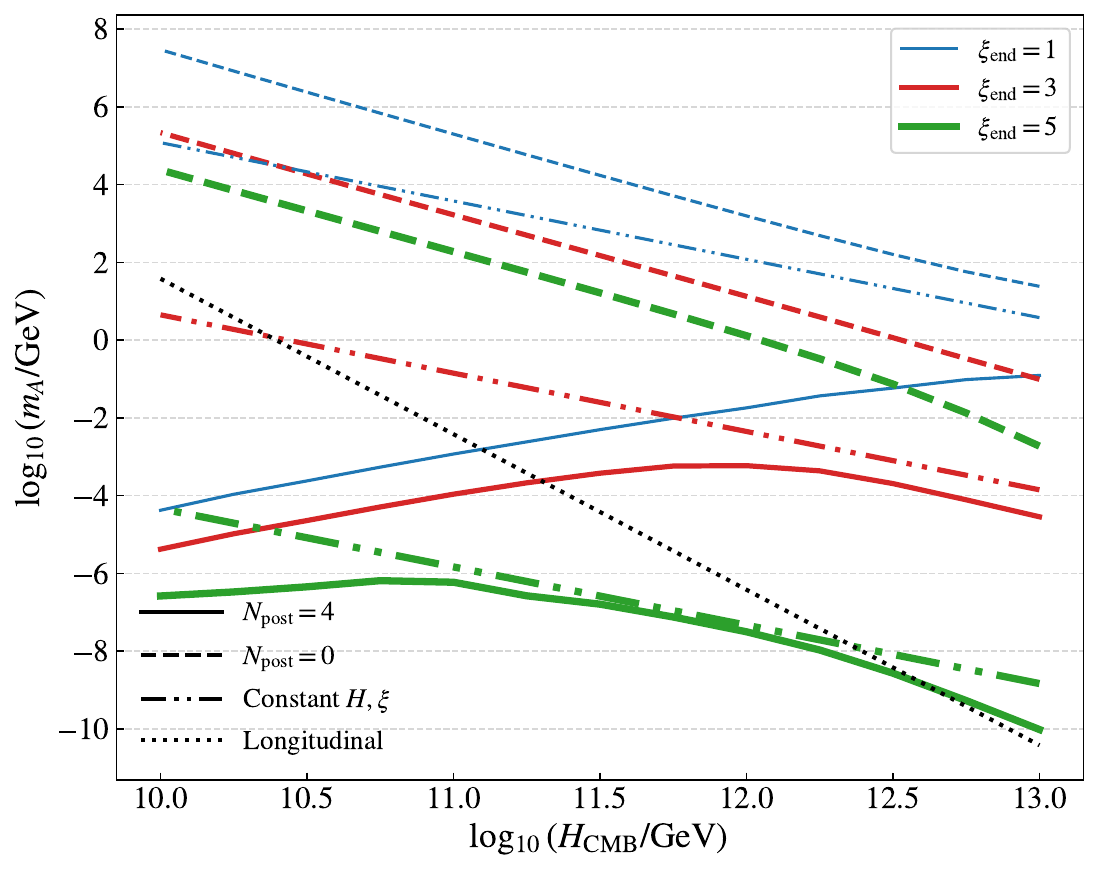}
    \caption{Parameter space in the $m_A$--$H_{\rm CMB}$ plane. For fixed values $\xi_{\rm end} = 1, 3, 5$, the curves indicate combinations of $(m_A, H_{\rm CMB})$ that reproduce a $100\%$ vector dark matter abundance, $\Omega_A h^2 = 0.12$; regions above each curve correspond to overproduction. The dashed lines correspond to production only during inflation, and the dash-dotted lines represent the analytical approximation with $H_{\rm CMB}$ and $\xi$ constant. The full evolution line is computed considering 4 e-folds after inflation has ended. The dotted black line represents the contribution from longitudinal modes.
    }
    \label{fig:paramspace}
\end{figure}

In fig.~\ref{fig:paramspace}, we show the parameter space that reproduces 100\% of the currently observed dark matter abundance considering instantaneous reheating at the end of production, i.e., $H_{\rm RH} = H_{\rm prod}$ in eq.~\eqref{eq:dilution}. In this case, $D \propto T_{\rm RH}^{-3} \propto H_{\rm prod}^{-3/2}$. The region above the lines are ruled out due to overproduction of dark matter, while below the line, we have underproduction.
Let us comment on each of the cases below:
\begin{itemize}
    \item \textbf{Constant $H$ and $\xi$} (dash-dotted lines). The production is described by the analytic expression eq.~\eqref{eq:Whittaker} and the results are consistent with ref.~\cite{Bastero-Gil:2018uel,Bastero-Gil:2021wsf} up an overall order of one factor. The dependence of required $m_A$ on $H_{\rm CMB}$ can be easily understood as follows. Since the tachyonic window is constant, we have $k/a \propto H$. This results in $n_A \propto H_{\rm CMB}^3 = H_{\rm prod}^3$ and after taking into account the dilution factor as discussed above, we obtain $m_A \propto H_{\rm CMB}^{-3/2}$.

    \item \textbf{Evolving $H$ and $\xi$ till the end of inflation, $N_{\rm post} =0$} (dashed lines). Compared to the previous case, we see by taking constant $\xi$, the production is overestimated by many orders of magnitude (the effect of evolving $H$ is subdominant). Due to the evolving $\xi$ and $H$, the tachyonic window is not constant and we see some deviations from $m_A \propto H_{\rm CMB}^{-3/2}$. Overall, with $\xi_{\rm end}=1$ to 5, one can obtain vector dark matter mass in the mass range from MeV to $10^4$ TeV for $H_{\rm CMB}$ in the range $10^{10}$ GeV to $10^{13}$ GeV.

    \item \textbf{Evolving $H$ and $\xi$ up till 4 e-folds after inflation, $N_{\rm post} =4$} (solid lines). 
    For a particular $\xi_{\rm end}$, we always observe an enhancement from post-inflationary particle production, lowering the required vector dark matter mass by several orders of magnitude with respect to inflationary scenario. 
    The total particle production exhibits a non-trivial dependence on both $\xi_{\rm end}$ and $H_{\rm CMB}$. In particular, from eq.~\eqref{eq:tachynoic_window_small_m}, the maximum $k/a$ that experiences tachyonic production goes as $2|\xi|H$. On the one hand, this results in smaller overall $k/a$ with decreasing $|\xi|$. On the other hand, for lower $H_{\rm CMB}$, as we can see in fig.~\ref{fig:xi_evolution}, $|\xi|$ increases relatively more, especially after inflation, resulting in a more efficient production. These competing effects, together with dilution factor, resulting in a nontrivial behavior we see in the plot. 
    In summary, including post-inflationary production, the mass scale of vector dark matter is reduced to the range 0.1 eV to 0.1 GeV.
    Finally, using eq.~\eqref{eq:Omega_A_perturbative}, we have verified that the perturbative production from $\phi \to AA$ remains subdominant in the parameter space we have considered here.
    
    Next we would like to comment on a few differences of our work in comparison to ref.~\cite{Jenks:2026ztv}. Firstly, we are focusing on the regime $\xi_{\rm end} \geq 1$ where tachyonic production plays a dominant role in comparison to parametric resonance while ref.~\cite{Jenks:2026ztv} focuses on weaker coupling regime $\xi_{\rm end} \ll 1$ which roughly translates to our $\xi_{\rm end} \lesssim 0.03$ for $H_{\rm end} = 10^{13}$ GeV. Secondly, we are considering a realistic inflaton potential which reproduces the observed CMB observables and as a result, a lower inflationary scale translates to a larger change in inflaton field velocity, resulting in more efficient production.
    Finally we do not consider the regime $m_A \gg H$ where the production experiences Boltzmann-like suppression, resulting in a second solution corresponding to a much larger $m_A$.
    
\end{itemize}

Noticeably, all masses in the parameter space obey $m_A/H \ll 1$, which, when producing the spectra, corresponds almost identically to $m_A = 0$. For this reason, most spectra shown in this study consider massless vector dark matter during production. A non-zero mass is only needed when computing $\Omega_A h^2$ from eq.~\eqref{eq:final_abundance}.
Finally, as a comparison, we show in  fig.~\ref{fig:paramspace} the dotted black line where longitudinal mode can make up all the dark matter from eq.~\eqref{eq:longitudinal_relic} with $\omega = 0$. We stress here again that it holds only when vector dark matter acquires mass before production.

\subsection{Minimum mass for consistent cosmology}

To have a consistent cosmology, one should make sure that vector dark matter becomes nonrelativistic by the time of matter-radiation equality at $T_{\rm eq} \sim 1$ eV with the corresponding scale factor $a_{\rm eq}$. From eq.~\eqref{eq:en_density}, we can determine the scale factor $a_m$ when $\rho_A a^3$ becomes constant, i.e., when $A$ energy density scales like matter density. By requiring $a_m < a_{\rm eq}$, we can then derive a lower bound on $m_A$.

\begin{figure}
    \centering
    \includegraphics[width=0.85\linewidth]{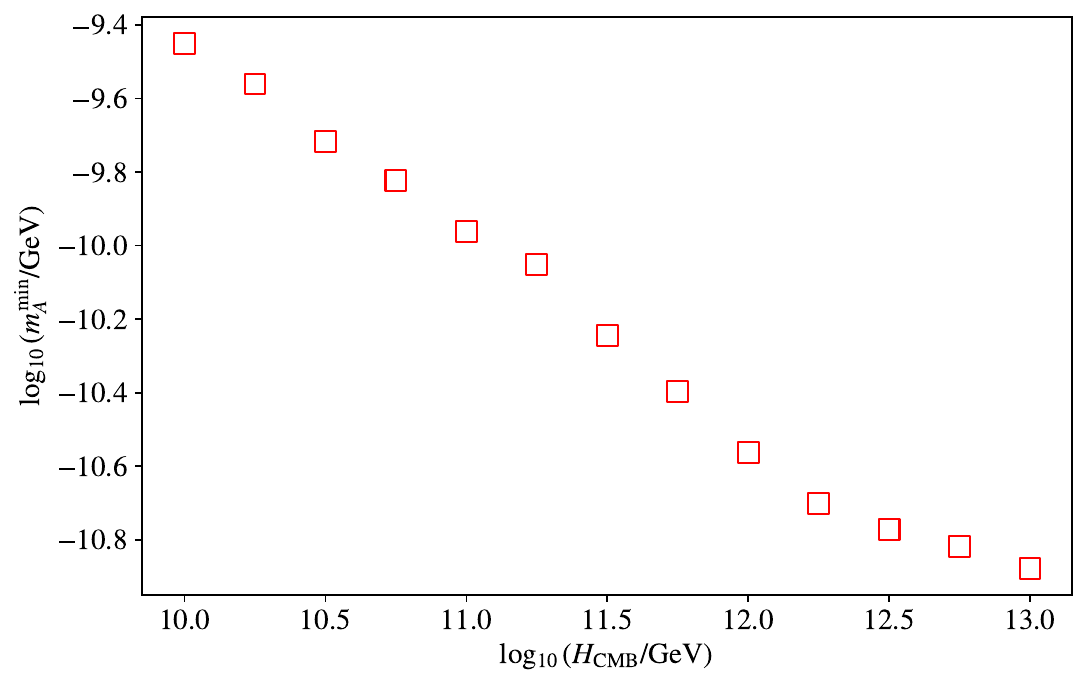}
    \caption{Minimum gauge boson mass that can become nonrelativistic before matter-radiation equality, as a function of inflationary energy scale, obtained from the field evolution up to $N_{\rm post}=4$. The masses are overall much smaller than those on fig.~\ref{fig:paramspace}, thus ensuring consistent cosmology.}
    \label{fig:minmass}
\end{figure}

From eq.~\eqref{eq:en_density}, we have, for $a > a_{\rm prod}$ 
\begin{equation}
    \rho_A (a,m_A)a^3 = \frac{1}{2\pi^2} \int dk\, k^2 \sqrt{(k/a)^2 + m_A^2}\, f_A({a_{\rm prod}}).
\end{equation}
Fixing the initial distribution $f_A(a_{\rm prod})$, we numerically evaluate $\rho_A(a)$ for different values of $m_A$ and determine $a_m(m_A)$ when $\rho_A(a_m, m_A)a_m^3 \simeq {\rm constant}$, i.e., $A$ becomes nonrelativistic. Numerically, we impose such that the variation $\delta \rho_A$ is small enough
\begin{equation}
\frac{\delta \rho_A(a)}{\rho_A(a)} < \delta_{\rm tol}, \qquad \forall a > a_m,
\end{equation}
where we set $\delta_{\rm tol} = 10^{-2}$. By varying $m_A$, we identify the minimum mass for which $a_m < a_{\rm eq}$. The resulting lower bounds as a function of the inflationary scale are shown in fig.~\ref{fig:minmass}. These bounds lie below the masses obtained in fig.~\ref{fig:paramspace}, confirming that the vector dark matter candidates in the parameter space satisfy the requirement of becoming nonrelativistic before matter-radiation equality.

\section{Phenomenological constraints}
\label{sec:pheno}

\subsection{Scalar non-Gaussianity}

As shown in ref.~\cite{Niu:2022quw}, at the CMB scale, the constraint from scalar non-Gaussianity is stronger than that from the scalar and tensor perturbations.
The most stringent constraint comes from the equilateral non-Gaussian curvature perturbations which can be parametrized in terms of the dimensionless quantity as
\begin{align}
	f_{\rm NL}^{\rm equil} &= \frac{10}{9} \frac{k^6}{(2\pi)^4} \frac{\langle\zeta_{\bf {k_1}}\zeta_{\bf {k_2}}\zeta_{\bf {k_3}}\rangle}{P_\zeta(k)^2}.
\end{align}
Here $\langle\zeta_{\bf {k_1}}\zeta_{\bf {k_2}}\zeta_{\bf {k_3}}\rangle$ is the three-point correlation function of the curvature perturbations $\zeta_{\bf k_i}$, $\bf k_i$ are momentum vectors with $|{\mathbf{ k_i}}| = k$. Planck measurements give a constraint of $f_{\rm NL}^{\rm equil} = -25 \pm 47$ at $68\%$ CL~\cite{Planck:2019kim}.
In the case where $m_A \ll H_{\rm CMB}$, refs~\cite{Barnaby:2010vf,Barnaby:2011vw,Barnaby:2011qe,Anber:2012du,Meerburg:2012id,Linde:2012bt,Domcke:2016bkh,Niu:2022quw} give
$|\xi_{\rm CMB}| \lesssim 2.5$. 

Here we would like stress the importance of considering the evolution of $\xi$ in a realistic inflationary model.
From figure \ref{fig:xi_evolution}, we see that the ratio $\xi_{\rm CMB}/\xi_{\rm end}$ increases by about two to four orders of magnitude by changing $H_{\rm CMB}$ from $10^{10}$ GeV to $10^{13}$ GeV. 
Since our consideration is limited to $\xi_{\rm end} \leq 5$, our scenario is not subject to the current constraint but might be probed in future measurements from the brightness-temperature fluctuations in the 21-cm line during the cosmic dark ages~\cite{Munoz:2015eqa}.

\subsection{Primordial gravitational waves}

While the tensor power spectrum or primordial gravitational waves at the CMB scale is suppressed, at smaller scales (higher $k$ or gravitational waves of higher frequencies), the amplitudes increase due to the enhanced production of gauge modes~\cite{Barnaby:2011qe,Anber:2012du,Domcke:2016bkh,Niu:2022quw,vonEckardstein:2025oic, xu2026highfrequencygravitationalwavesaxion}.

From eq.~\eqref{eq:N_bound}, we can determine the frequency $f = k/(2\pi)$ (setting the scale factor today $a_0 = 1$) corresponding to mode which leaves the horizon after the CMB scale through
\begin{equation}
	\ln \frac{f_{\rm CMB}}{f} = N_{\rm end} - N_k,
\end{equation}
where $N_k$ is the number of $e$-foldings left before the end of inflation (at the end of inflation $N_k = 0$) and 
\begin{equation}
	f_{\rm CMB} = 7.73 \times 10^{-17} \, {\rm Hz}\left(\frac{k_{\rm CMB}/a_0}{0.05\,{\rm Mpc}^{-1}} \right).
\end{equation}
For instance, for $N_{\rm end} = 70$, kHz frequencies correspond to gravitational waves produced around $N_k = 26$ e-folds before the end of inflation.

Ref.~\cite{Niu:2022quw} has studied the same model and shown that future pulsar timing arrays such as SKA~\cite{Janssen:2014dka} and IPTA~\cite{Verbiest:2016vem} can probe frequencies around nHz, while future gravitational wave observatories, namely the space-based LISA~\cite{LISA:2017pwj}, BBO~\cite{Harry:2006fi} and DECIGO~\cite{Kudoh:2005as,Kawamura:2020pcg}, and the ground-based ET~\cite{Hild:2008ng}, will be sensitive to frequencies from mHz to kHz.
A detailed computation of the gravitational wave spectrum, and of which part of it corresponds to the viable vector dark matter parameter space, is left for future work. Additionally, post-inflationary enhancement of gravitational wave modes in weak backreaction regime has also been studied in ref.~\cite{xu2026highfrequencygravitationalwavesaxion}, where it is shown how high frequency modes strongly influence the tensor power spectrum to produce non-trivial effects.

\section{Conclusions}\label{sec:conclusions}

Dark vector boson can be produced during and after inflation via a Chern--Simons coupling to a pseudoscalar inflaton field and be responsible for the entirety of dark matter abundance currently observed. This mechanism was previously studied, but considered only inflationary production followed by instantaneous reheating. 
Post-inflationary production, however, can enhance the final number density by several orders of magnitude depending on the choice of inflationary parameters. Due to the sharp increase of the inflaton field velocity, which affects the coupling parameter $\xi$, production is concentrated near the end of inflation and gets further enhanced after inflation ends. Furthermore, the alternation in sign of the field velocity results in production of both transverse modes of vector boson, as opposed to the inflationary case. While the parity asymmetry between the two modes is washed out at lower inflationary scales, it remains noticeable at higher scales.

By considering a realistic $\alpha$-attractor inflationary potential which reproduces the CMB observables, we have shown that
dark vector boson production peaks at a parameter-dependent time during the post-inflationary era, followed by the continuous (small) production of higher-momentum modes until reheating happens. By considering inflationary Hubble scale in the range from $H_{\rm CMB} = 10^{10}$ GeV to $10^{13}$ GeV, particle production was calculated up to 4 e-folds after inflation, by which the peak 
production has been reached. 
Focusing on the parameter space with $\xi_{\rm end} = 1$ to $5$ where backreactions are negligible, viable dark matter mass ranges from 0.1 eV to 0.1 GeV. This should be contrasted to the viable range of MeV to $10^4$ TeV assuming production stops right at the end of inflation.

Finally, we have verified that all resulting vector dark matter masses are sufficiently large for the vector boson to become nonrelativistic before radiation-matter equality. A promising avenue to probe this scenario is the primordial gravitational wave background sourced by the enhanced gauge field production during the last stages of inflation, which falls within the reach of future pulsar timing arrays (nHz) and gravitational wave interferometers (mHz to kHz). Since the same gauge field production also sets the dark matter abundance, such a signal could be correlated with the vector dark matter parameters, a connection we plan to explore in future work.

\section*{Note added}

During the writing of our manuscript, we became aware of an independent study by ref.~\cite{Bastero-Gil:2026fgx} on closely related topic. 
While we have focused on matching the CMB observables considering $\alpha$-attractor potentials, they have focused on perturbative reheating dynamics using quadratic and quartic potentials. This has resulted in differences in our viable vector dark matter parameter space as a function of the inflationary Hubble scale. We would like to thank the authors of ref.~\cite{Bastero-Gil:2026fgx} for inspiring discussions, for pointing out the production from perturbative inflaton decay $\phi \to AA$, for sharing their preliminary draft, and for coordinating the joint arXiv submission of our complementary studies.

\begin{acknowledgments}
We thank Shaikh Saad for his insightful discussions and collaboration in the initial stage of the work. 
GHS was financed in part by the Coordenação de Aperfeiçoamento de Pessoal de Nível Superior – Brasil (CAPES) – Finance Code 001. 
CSF acknowledges the support by Fundação de Amparo à Pesquisa do Estado de São Paulo (FAPESP) Contract No. 2019/11197-6  and Conselho Nacional de Desenvolvimento Científico e Tecnológico (CNPq) under Contract No. 304917/2023-0, and the support from the ICTP through the Associates Programme (2023-2028). MHR was supported by the Generalitat Valenciana project CIPROM/2021/054
and CIPROM/2022/66 and the Spanish AEI-MICINN PID2020-113334GB-I00
(AEI/10.13039/501100011033) when part of this work was done.
The authors acknowledge the computational resources provided by the Multi-user Computer Center (CCM) of Universidade Federal do ABC (UFABC).
\end{acknowledgments}

\bibliography{references}
\bibliographystyle{JHEP}

\end{document}